\documentclass[a4paper,11pt]{article}
\usepackage{jheppub}
\usepackage{lineno}
\usepackage{graphicx}
\usepackage{hhline}
\usepackage{mathrsfs}
\usepackage[normalem]{ulem}
\usepackage{soul}
\usepackage{mathtools}
\usepackage{float}
\usepackage{xcolor}
\usepackage{multirow}
\usepackage{booktabs}

\usepackage[dvipsnames]{xcolor}
\hypersetup{
    colorlinks=true,
    linkcolor=BrickRed,
    citecolor=NavyBlue,
    urlcolor=NavyBlue,
    pdftitle={Learning the real-space renormalisation group via the flow-improved Jarzynski equality},
    pdfauthor={Elia Cellini, Gurtej Kanwar, Satria Widyanto},
    pdfpagemode=FullScreen,
    bookmarksopen=true,
}

\graphicspath{{./figures/}}

\newcommand{\obs}[0]{\mathcal{O}}

\title{\boldmath Learning the real-space renormalisation group \\
via the flow-improved Jarzynski equality}

\author[a]{Elia Cellini,}
\author[a]{Gurtej Kanwar,}
\author[a]{Satria Widyanto}

\affiliation[a]{Higgs Centre for Theoretical Physics, School of Physics and Astronomy,\\
University of Edinburgh, EH9 3FD Edinburgh, United Kingdom}

\abstract{
Real-space renormalisation group (RG) transformations can be implemented by stochastically blocking fine lattice configurations to produce coarse configurations with half the resolution.
In this setting, we demonstrate that upscaling from coarse to fine lattices can be performed using conditional stochastic normalising flows, where an increasing number of annealing steps systematically gives better sample quality and reduces reweighting noise.
Applying the Jarzynski equality then gives unbiased estimates for the coarse probability density, from which the coarse action can be determined by a simple regression. We show that this procedure accurately matches the RG-transformed coarse action in the CP$^1$, CP$^2$ and CP$^3$ models, even with an ultra-local ansatz with a $3 \times 3$ footprint.
Unbiased sampling of both coarse and fine degrees of freedom can be performed using reweighting factors derived from the same Jarzynski equality.
}

\toccontinuoustrue
\renewcommand{\beforetochook}{\bigskip\bigskip}

\begin{document}
\maketitle
\flushbottom
\clearpage

\section{Introduction}
\label{sec:intro}

Lattice field theory is a vital tool in the study of strongly interacting field theories. In many regimes, numerical lattice simulations provide the only systematically improvable method of constraining observable properties of such theories. In particle physics, lattice Quantum Chromodynamics (QCD) calculations have for example played an increasingly central role in theoretical determinations of fundamental Standard Model quantities;
recent examples include the strong coupling~\cite{Bruno:2017gxd,DelDebbio:2021ryq,DallaBrida:2025ymw} or hadronic contributions to the muon $g-2$~\cite{RBC:2018dos,Giusti:2019xct,Borsanyi:2020mff,Lehner:2020crt,Wang:2022lkq,Aubin:2022hgm,Ce:2022kxy,ExtendedTwistedMass:2022jpw,RBC:2023pvn,Kuberski:2024bcj,Boccaletti:2024guq,Spiegel:2024dec,RBC:2024fic,Djukanovic:2024cmq,ExtendedTwistedMass:2024nyi,MILC:2024ryz,Bazavov:2024eou,Blum:2019ugy,Chao:2021tvp,Chao:2022xzg,Blum:2023vlm,Fodor:2024jyn,Aliberti:2025beg}. These theoretical predictions are required to confront experimental data in order to validate or extend the Standard Model.
Beyond high-energy physics, lattice simulations have for example been used to access critical phenomena and understand phase transitions in statistical systems~\cite{Binder:1997, Marinari:1997ut, Landau:2021, Pelissetto:2000ek}.

The general formulation of a lattice field theory assigns degrees of freedom to a geometrical lattice of sites. Depending on the theory, these lattice fields may be discrete (such as in the Ising model) or continuous (such as in a $\phi^4$ scalar theory). While the methodology developed in this work is applicable in both cases, we focus attention on continuous variables, as this has the most relevance for typical field theories considered for high-energy physics. The central task in most lattice calculations is to estimate statistical expectation values of observables over configurations of these fields with respect to the Boltzmann distribution,
\begin{equation} \label{eq:obs}
    \left< \obs \right> \equiv \frac{1}{Z} \int \mathcal{D}x \, \obs(x) \, e^{-S(x)},
    \qquad
    Z \equiv \int \mathcal{D}x \, e^{-S(x)},
\end{equation}
where the integral is over all field configurations $x$, $S(x)$ is the action (or energy function) of the theory, and $\obs(x)$ represents any observable quantity (e.g., a correlation function). Because this is a high-dimensional, complicated sampling problem, direct Monte Carlo sampling is generally not possible. Instead, typical calculations use Markov Chain Monte Carlo (MCMC), building an ensemble of nearly uncorrelated samples drawn from one or more thermalised Markov chains, over which the expectation value in eq.~\eqref{eq:obs} can be estimated by a sample mean. By increasing the size of the MCMC ensemble, statistical uncertainties on measured observables can be systematically decreased.

In lattice calculations for quantum field theories, it is crucial to perform calculations with several discretisations of the underlying theory, varying the lattice spacing $a$ and extrapolating observables to the continuum limit ($a \to 0$). An analogous scaling direction is important in the study of critical phenomena, where this corresponds to tuning the theory towards a second-order critical point.
Despite the incredible successes across a wide range of applications, sampling near the continuum limit (or criticality) remains a fundamental challenge in many applications due to critical slowing down: Markov-chain autocorrelations diverge as the correlation length of the system grows large relative to the lattice spacing, requiring increasingly many steps to produce an independent ensemble of a given size~\cite{Wolff:1989wq,Schaefer:2010hu}. The basic computational cost of each step also grows, as fixing the total physical volume of the system requires increasing the number of lattice sites while approaching the continuum limit. In lattice QCD, this for example leads to difficulties controlling the form of continuum extrapolations~\cite{Schaefer:2010hu, DelDebbio:2021ryq,Husung:2021mfl} or challenges in implementing $b$ quarks on the lattice~\cite{Tsang:2023nay,FLAG:2024oxs}.

These challenges have motivated efforts to accelerate Monte Carlo sampling in lattice field theories by various means. Recently, methods inspired by machine learning concepts have received increasing attention. Rapid breakthroughs in analogous sampling problems in image, text, and multi-modal generation~\cite{Vaswani:2017atn,Kaplan:2020sll,Hoffmann:2022col,Ramesh:2022hir,Peebles:2023sdm,Alayrac:2022flam,Chameleon:2024mmm} have motivated a growing program aimed at adapting and extending these methods for lattice field theory. A sizable subset of this program has developed generative models based on learned transformations of field configurations, often using machine-learning parameterisations incorporating neural networks and associated optimisation methods based on stochastic gradient descent. Early methods focused on normalising flows---learned deterministic transformations that map a trivial distribution directly to the target Boltzmann distribution~\cite{Tabak:2010nf,Tabak:2013nf,Rezende:2015icml,Papamakarios:2021}. Exactness in these approaches is restored by a global reweighting or Metropolis step, whose efficiency degrades exponentially with the volume~\cite{Noe:2019boltzmann,Albergo:2019eim,Nicoli:2019gun,Abbott:2022zsh}, or by MCMC simulation in the transformed variables, which requires evaluating the expensive flow repeatedly for each update~\cite{Luscher:2009eq,Li:2018ihr}. Despite these challenges, early applications have been demonstrated for a range of lattice field theories~\cite{Bacchio:2022vje,Albergo:2019eim,Hackett:2021idh,deHaan:2021erb,Nicoli:2020njz,Caselle:2022acb,Singha:2022icw,Komijani:2023fzy,Caselle:2023mvh,Gerdes:2022eve,Albandea:2023wgd,Albandea:2023ais,Mate:2024huc,Caselle:2024ent,Kanaujia:2024zrq,Kanaujia:2025jru,Ihssen:2025ybn,Singha:2026slc,Hasenfratz:2026mae,Hasenfratz:2026azk,Kanwar:2020xzo,Boyda:2020hsi,Singha:2023xxq,Albergo:2022qfi,Abbott:2022hkm,Abbott:2022zsh,Abbott:2024kfc,Hermansson-Truedsson:2026zlp}.

A complementary approach builds on non-equilibrium statistical mechanics: Jarzynski's equality and annealed importance sampling~\cite{Jarzynski:1996oqb, Jarzynski:1997ef,Neal:2001hwj} transport configurations along a sequence of interpolating actions using MCMC updates, with weights that remain exact for any protocol. In this case, scaling the number of steps linearly with the volume achieves a fixed precision. In lattice field theory, these methods have been used to compute free-energy differences and for sampling~\cite{Caselle:2016wsw,Alba:2016bcp,Caselle:2018kap,Francesconi:2020fgi,Bulgarelli:2023ofi,Albergo:2024trn,Bonanno:2024udh,Vadacchino:2024lob,Bulgarelli:2025riv,Bonanno:2026dyt,Chen:2026bqw}. Recent hybrid methods, such as stochastic normalising flows~\cite{Wu:2020snf,Caselle:2022acb,Bulgarelli:2024brv,Bonanno:2025pdp,Bonanno:2026zqy} and diffusion models~\cite{Wang:2023exq,Aarts:2024rsl,Lou:2023obs,Zhu:2024kiu,Zhu:2025pmw,Aarts:2025lpi,Vega:2025hgz,Kanwar:2025wuc,Aarts:2026zzr,Alharazin:2026lcb,Komijani:2026lan,Komijani:2026ows,Tomiya:2026tbc,Kanwar:2026prt,Vega:2026lrm,Tomiya:2026fjk}, combine learned components with stochastic dynamics to further reduce the cost needed for a given precision or to increase the achievable precision.

A basic application of these methods involves optimising field transformations that act on all degrees of freedom simultaneously. The simplicity of this approach is appealing, but it requires transformations to act on a wide range of length scales, from the lattice spacing at least up to the correlation length of the theory. Moreover, one also expects that for training, lattice geometries must be larger than the correlation length to capture the needed transformations over all scales, in which case critical slowing down affects the training itself~\cite{DelDebbio:2021qwf,DelDebbio:2021mts,Abbott:2022zsh,Komijani:2023fzy,Finkenrath:2024tdp,DelBono:2026csd}. A pragmatic solution may be training at volumes smaller than the correlation length, which is sufficient to capture enough structure for effective training in certain cases~\cite{Finkenrath:2022ogg,Albandea:2023wgd,Gerdes:2022eve,He:2025inl,Bonanno:2025pdp,Aarts:2026zzr,Abbott:2026ylv}.
However, an approach aiming to fully address critical slowing down will likely need to structurally solve these problems.

Here we focus on ideas based on explicit scale separation and the renormalisation group (RG). Unlike generic problem domains such as image generation, distributions in lattice field theory are highly regular due to locality, translational invariance, and universality near the continuum limit. In particular, these properties ensure that coarse (long-range) degrees of freedom that are isolated by an RG transformation themselves satisfy a local, translationally invariant distribution and encode the relevant infrared physical information of the theory. This idea has led to more structured approaches to the problem of multi-scale sampling, including multigrid Monte Carlo~\cite{Goodman:1986pv,Goodman:1989jw,Edwards:1990hu,Edwards:1991eg,Hasenbusch:1991aj,Hasenbusch:1992tx,Mendes:1996ze} and related RG approaches~\cite{Schmidt:1983rg,Brandt:2001rmg,Ron:2002inv,Endres:2015yca,Detmold:2016rnh,Detmold:2018zgk}, which exploit the faster mixing time on coarser lattices. A central difficulty they share is that the distribution of the coarse degrees of freedom is not known in closed form, and must be either approximated or bypassed.

In the context of generative models, one application of these ideas is in developing upscaling samplers that aim to \emph{invert} the RG transformation on the sampled distribution. Several works have developed unconstrained samplers that introduce degrees of freedom using a hierarchy of spatial scales, from coarse to fine components of the field~\cite{Li:2018ihr,Hu:2019nea,Bialas:2022bdl,Bauer:2024byr,Bialas:2025hxu,Singha:2026qyx}; while these samplers do not directly separate degrees of freedom according to an RG transformation, one might expect this structure to emerge naturally due to inductive bias imposed by standard local transformations used to couple degrees of freedom at each scale. A related separation is exploited in molecular simulation, where learned generative models supply nonlocal proposals for a reduced set of collective variables while the remaining degrees of freedom are updated by local dynamics~\cite{Tamagnone:2024cgnf,Schonle:2026cvu}. Other works have developed samplers that directly aim to invert a fixed RG process, defined by decimation~\cite{Bialas:2022qbs,Abbott:2024knk,Singha:2025lsd,Singha:2026slc}, wavelets and other blocking schemes~\cite{Marchand:2022fxp,Guth:2022,Voleti:2024multi,Rancon:2025him,Hasenfratz:2026mae,Hasenfratz:2026azk,Bachtis:2026ybr}, or momentum-space RG~\cite{Cotler:2023lem,Gerdes:2024iyg,Masuki:2025,Masuki:2026}. Analogous deterministic upscaling models that structurally follow the RG process without exactly inverting it at the level of the distribution have also been proposed~\cite{Bachtis:2021eww,Bachtis:2023ykk}.

This leaves the issue of determining the coarse-field distribution---or equivalently the coarse action---that results from applying the \emph{forward} RG transformation. While the approaches above implicitly encode this information via the sampling transformation, it is also possible to learn the coarse action directly. For example, parameterisations of a coarse action may be optimised to match a given fine-level action using methods such as score-matching~\cite{Izvekov:2005mscg,Noid:2008mscg,Wang:2019cgnet,Marchand:2022fxp,lempereur2026hierarchic,Shukla:2025wze}, maximum likelihood~\cite{Shell:2008rel,Kohler:2023flow,Hou:2023zka}, Monte Carlo renormalisation group techniques~\cite{Swendsen:1979gn,Swendsen:1984ck,Creutz:1984fj,Gonzalez-Arroyo:1986kdu,Hasenbusch:1994ne,QCD-TARO:1999mox,Ron:2017avx}, or saddle-point conditions~\cite{Holland:2024muu,Holland:2025fsa}. At a theoretical level, this opens the door to studying scaling exponents and other properties of the RG flow directly. At a practical level, it provides a way to replace or augment the RG-inspired generative model steps described above: by explicitly parameterising and learning coarse actions over an RG trajectory, ordinary MCMC methods become applicable to generate or improve samples at each scale of an RG hierarchy.

In this work, we put forward a method to learn both the inverse sampling direction and the forward action transformation under the renormalisation group simultaneously. Combining both components leads to a better decomposition of the learning and sampling tasks involved in each case. The outline of the method is as follows. We first fix an RG step by choosing a fine-level action and stochastic blocking kernel. An upscaling sampler is then trained at this level to invert the RG transformation defined by the stochastic blocking step. Here, we apply stochastic normalising flows~\cite{Wu:2020snf}, which incrementally decouple the fine-level degrees of freedom from those at the coarse level using a combination of flow and stochastic transformations. The key insight is that the reweighting factors of this stochastic normalising flow trained for upscaling provide unbiased estimates of the exact probability density of the coarse-level configurations; in other words, the upscaling flow provides a controlled way to integrate out the fine-level degrees of freedom, leaving behind the RG-transformed coarse action.
This is given in the annealing framework by the Jarzynski equality, where the precision of this estimate increases both as the model quality is improved and as the number of annealing steps is increased.
Using Jarzynski estimates of the coarse action, we then regress its functional form using score-matching. Given the RG-transformed action, this procedure can be recursively applied over multiple levels to learn a full RG trajectory; here we focus on the implementation and properties of a single level of matching.

Using the learned upscaling flow for efficient Jarzynski estimates and subsequent fits of the coarse action is the main new step developed in this work.
Working in this framework provides a number of advantages:
\begin{itemize}
    \item The precision of Jarzynski estimates of the coarse action \emph{scales with the number of annealing steps} used. This is beneficial in the regression step and for computing global reweighting factors for unbiased measurements.
    \item Using a \emph{stochastic blocking} keeps the coarse field variables separate from the fine field samples, whereas a deterministic blocking scheme would need to embed the coarse variables via a constraint on the fine samples.
    \item The upscaling distribution and the coarse action are both \emph{local}, regardless of the correlation length, and training the inverse RG sampler is then insensitive to the coarse-sample distribution. This allows using short-ranged models, training in unphysically small volumes, and assuming rapidly convergent sampling of the inverse-RG step.
\end{itemize}

The learned coarse action and inverse RG sampler can be combined to give an efficient sampling algorithm: sample the coarse variables using the learned action, estimate reweighting factors for each coarse sample, then conditionally sample the fine variables for each coarse sample. The latter step can either be achieved together with the estimation of weights in a non-equilibrium sampling scheme, or the variables can be drawn separately using their exact equilibrium distribution, which is cheap to sample. While we focus in this work on these systematically exact reweighting approaches, a version with asymptotic guarantees is possible by instead rethermalising the fine samples according to the full action~\cite{Hasenfratz:2026azk,Hasenfratz:2026mae}.

To demonstrate these ideas, we implement the method for the two-dimensional CP$^{N-1}$ non-linear sigma model with $N \in \{2, 3, 4\}$. This theory shares many of the features of QCD, including asymptotic freedom, topological instantons, and a mass gap~\cite{DAdda:1978vbw}. The $N=2$ case reduces to the O(3) model, where an exact cluster algorithm eliminates critical slowing down~\cite{Swendsen:1987ce,Wolff:1988uh}; however, no algorithm
with comparable efficiency is known for this lattice field theory when $N > 2$, making this a meaningful target for testing new ideas. Code and data for reproducing this work are available at \href{https://github.com/eliacellini/jarzynskiIRG}{github.com/eliacellini/jarzynskiIRG}.

The remainder of the work is structured as follows. The full methodology is detailed in Section~\ref{sec:methodology}. The implementation and optimisation required to apply the method to CP$^{N-1}$ are discussed in Section~\ref{sec:cpn-impl}. Results demonstrating the correctness and efficiency of sampling are shown in Section~\ref{sec:results}. Finally, Section~\ref{sec:conclusions} summarises our conclusions and provides an outlook for future work.

\section{Methodology}
\label{sec:methodology}
We first lay out the machinery that one can use to perform forward RG matching and inverse RG sampling. Starting by defining the RG transformation on samples and the associated distributions, we then show that the challenging part of our strategy reduces to finding a closed-form coarse action and formulate a way to do so. Finally, the task of upscaling the coarse configurations to obtain the unbiased estimate of fine observables and a decomposition of the associated reweighting variance is discussed.

\subsection{RG blocking and its inverse}
\label{subsect:block-inverse}
Consider the problem of sampling a lattice field configuration denoted by $x$ from a distribution $p_f(x) = \exp(-S_f(x))/Z$, where $Z = \int \mathcal{D}x \, \exp(-S_f(x))$. This target distribution is taken to be the finest level of an RG hierarchy. We focus on one level of RG transformation, implemented by a stochastic blocking kernel $T(y|x)$ that defines the conditional distribution for sampling a coarse configuration $y$, given $x$. To form a proper RG transformation, $y$ should have fewer degrees of freedom than $x$ (typically half the number of lattice sites in each direction) and the blocking kernel should couple $y$ to the long-range fluctuations of $x$. We also assume that $T(y|x)$ is relatively efficient to sample.

The coarse configurations produced by such blocking will be distributed according to a coarse-level probability distribution which we denote $p_{c}(y)$. Using Bayes' theorem, we can also define the \emph{upscaling} probability distribution
\begin{equation}
    \label{eq:upscaling-dist}
    F(x|y) \equiv \frac{p_f(x)T(y|x)}{p_c(y)}=\frac{1}{Z}\frac{\exp(-S(x|y))}{p_c(y)} .
\end{equation}
This distribution describes the probability of sampling $x$ conditioned on a fixed coarse sample $y$; the unnormalised upscaling action is denoted by $S(x|y) \equiv -\log(T(y|x)) + S_f(x)$.
Supposing we are able to sample from $p_c(y)$, observable estimates can be obtained using
\begin{equation}
    \label{eq:rg-est}
    \langle O\rangle = \mathbb{E}_{p_c(y)}[\mathbb{E}_{F(x|y)}[O(x)]],
\end{equation}
where $\mathbb{E}[.]$ denotes the statistical expectation value over the identified distribution. Given the structure of the RG transformation, the coarse distribution $p_c(y)$ is expected to capture the infrared physical information, while sampling $F(x|y)$ fills in short-distance information. The latter property suggests that $F$ has short correlation length, and consequently also short autocorrelation time; this property is confirmed in Section~\ref{sec:cpn-impl}. Any remaining critical slowing-down effects must then appear in $p_c(y)$. However, the coarse distribution has twice the lattice spacing and consequently a much milder sampling problem.

While the $x$-dependence required to sample $F(x|y)$ can be constructed directly from $p_f(x)$ and $T(y|x)$, the $y$-dependence inside $p_c(y)$ cannot be inferred in a trivial manner. This provides a challenge, as one needs to sample coarse configurations according to $p_c(y)$ before carrying out the conditional sampling. As an immediate solution, we need a method to estimate, and ideally directly compute, the value of $p_c(y)$ for a given coarse configuration. 

\subsection{Estimating the coarse distribution using Jarzynski's equality}
As an immediate consequence of eq.~\eqref{eq:upscaling-dist}, 
the coarse probability $p_c(y)$ can be thought of as the normalisation constant of $F(x|y)$,
\begin{equation}
    \label{eq:action-coarse-v2}
     p_c(y) = \frac{1}{Z}\int \mathcal{D}x\ e^{-S(x|y)}.
\end{equation}
We therefore consider methods to estimate $p_c(y)$ as a normalising constant, conditional on $y$.
Standard methods include thermodynamic integration~\cite{Kirkwood:1935ti}, simple one-sided reweighting, and Bennett's two-sided acceptance ratio~\cite{bennett1976efficient}. While suitable in some contexts, thermodynamic integration suffers from systematic integrator error, while reweighting or BAR suffers from noise that is exponentially severe in the volume. To avoid these issues, we here focus on algorithms based on Jarzynski's equality~\cite{Jarzynski:1996oqb}, which provides both unbiased estimates and systematically improvable error with polynomial volume scaling.

To estimate $p_c(y)$, we define a conditional annealing path $S_t(x|y)$ connecting an action with known normalisation $Z_0(y)$ at $t=0$ to the target conditional action at $t=1$. We denote the time-dependent normaliser along this annealing path by
\begin{equation}
    \label{eq:jarz-path}
    Z_t(y) = \int \mathcal{D}x~\exp(-S_t(x|y))
\end{equation}
from which we can identify $p_c(y) = Z_1(y) / Z$.
We then discretise the path $S_t(x|y)$ into a sequence with time coordinates $\{t_0, t_1, ..., t_{n_{\rm step}}\}$. For simplicity, we work with equal time steps $t_{i+1}-t_i=\Delta t=1/{n_{\rm step}}$ for all $i$. This path is used to incrementally transport a pair $\{x^t,w_t\}$ consisting of a configuration $x^t$ and its importance weight $w_t$ along a trajectory $\gamma = \{\{x^0,w_0\},\{x^{\Delta t}, w_{\Delta t}\}, ..., \{x^1, w_1\}\}$.
This transport is constructed such that weighted configurations are unbiased for the distribution proportional to $\exp(-S_t(x|y))$, for all $t$. In particular, this implies that the weights give an unbiased estimate of the normaliser or of observables as
\begin{equation} \label{eq:non-eq-weights}
    \mathbb{E}_\gamma[w_t] = \frac{Z_t(y)}{Z_0(y)}, \qquad
    \frac{\mathbb{E}_\gamma[w_t O(x_t)]}{\mathbb{E}_\gamma[w_t]} = \mathbb{E}_{F_t(x|y)}[O(x)].
\end{equation}
Critically, this also leads to the \emph{Jarzynski equality}~\cite{Crooks:1999ttd,Jarzynski:1996oqb} which in this context states that evaluating at $t=1$, using $w \equiv w_1$, gives an unbiased estimate of the coarse distribution,
\begin{equation} \label{eq:jarz-est}
    p_c(y) = \frac{Z_0(y)}{Z} \mathbb{E}_\gamma[w].
\end{equation}

A simple procedure that satisfies eq.~\eqref{eq:non-eq-weights} is for each $t$ to propose $\tilde{x}^{t+\Delta t} = x^t$,  update the weight $w_t \rightarrow w_{t+\Delta t}$
by incrementing $W_t \equiv - \log(w_t)$\footnote{This dimensionless quantity $W_t$ can also be viewed as thermodynamic work performed on the system by moving the configuration $x_t$ from $t$ to $t+\Delta t$.} according to
\begin{equation}
    \label{eq:jarz-work}
    \Delta W_{t} = W_{t+\Delta t} - W_t = S_{t+\Delta t}(\tilde{x}^{t+\Delta t}|y) - S_{t}(x^{t}|y) ,
\end{equation}
then apply an MCMC kernel $K_{t}$ targeting $S_{t+\Delta t}(x|y)$ to obtain $x^{t+\Delta t} = K_{t}(\tilde{x}^{t+\Delta t})$.
This method is known as Annealed Importance Sampling (AIS)~\cite{Neal:2001hwj} and also often appears in non-equilibrium simulations of lattice field theory~\cite{Caselle:2016wsw,Alba:2016bcp,Caselle:2018kap,Francesconi:2020fgi,Bulgarelli:2023ofi,Albergo:2024trn,Bonanno:2024udh,Vadacchino:2024lob,Bulgarelli:2025riv,Bonanno:2026dyt,Chen:2026bqw}.

The quality of the Jarzynski estimate for a fixed $y$ depends on the conditional variance over the annealing trajectories, ${\rm Var}_{\gamma}(w)$. For problems with many degrees of freedom, the overlap between neighbouring distributions at neighbouring time steps $t$ and $t + \Delta t$ must be controlled to keep the importance weight's variance low. This can be accomplished by using a large number of annealing steps, as under independence and asymptotic assumptions we have~\cite{Neal:2001hwj, Jarzynski:1996oqb}
\begin{equation}
    \label{eq:var-scaling}
    {\rm Var_\gamma(W)}= \frac{A}{n_{\rm step}}
    \qquad \text{and} \qquad
    {\rm Var}_\gamma(w) = \mathbb{E}_{\gamma}[w]^2 \left[\exp\left(\frac{A}{n_{\rm step}}\right)-1\right] ,
\end{equation}
where $A$ is a constant set by the annealing procedure. Typically $A$ scales linearly with the volume $V$, such that choosing $n_{\rm step}\propto V$ is sufficient to achieve fixed precision.

While this scaling is general, the prefactor $A$ can be systematically improved by using a flow transport term that helps move the sample between points~\cite{Vaikuntanathan:2008zz, Vaikuntanathan_2011}. In this work, we specifically use stochastic normalising flows (SNFs)~\cite{Wu:2020snf, Caselle:2022acb}, where the transport at each time interval is parametrised by a conditional flow transformation
\begin{equation}
    \label{eq:flow-gen}
    \tilde{x}^{t+\Delta t} = H_{t}(x^t|y) .
\end{equation}
In this case, the contribution to the weights becomes
\begin{equation}
    \label{eq:snf-work}
    \Delta W_{t} = S_{t+\Delta t}(\tilde{x}^{t+\Delta t}|y) -S_{t}(x^t|y) - \log(J_{t}(x^t|y)),
\end{equation}
where $J_{t}(x^t|y)=\det(\nabla H_{t})$ is the determinant of the Jacobian induced by the flow transformation at $t$. To reduce the prefactor $A$, this flow can be trained to either minimise the global variance of $w$ or equivalently to transport samples exactly between the distributions given by $S_t(\cdot|y)$ and $S_{t+\Delta t}(\cdot |y)$, such that $\Delta W$ is constant over all $x^t$.
Below, we use the latter condition, optimising the flow to minimise $\mathrm{Var}[\Delta W_t]$, as this avoids the need to backpropagate through the definition of the total weight $w$.

\begin{figure}[!t]
    \centering
    \begin{minipage}{0.32\textwidth}
    \includegraphics{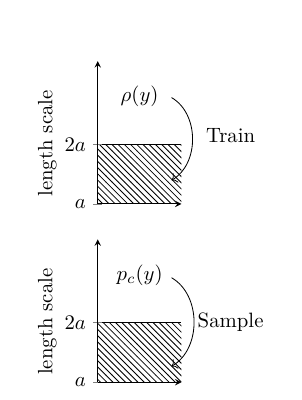}
    \end{minipage}
    \begin{minipage}{0.65\textwidth}
    \includegraphics{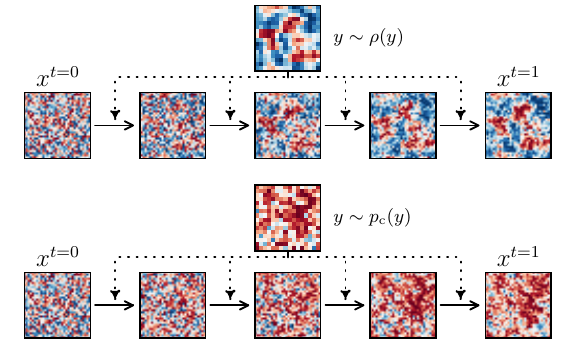}
    \end{minipage}
    
    \caption{A schematic view of our annealed sampling procedure used for evaluating the Jarzynski equality for $p_c(y)$. The sampled trajectory $\gamma$ (samples $x^t$ connected by solid arrows) sequentially introduces structure that matches the long-range information of the coarse sample while introducing the correct short-distance fluctuations. The normaliser computed from this process gives an unbiased estimate for $p_c(y)$ which is used either for training or reweighting samples.}
    \label{fig:snf-scheme}
\end{figure}

For the same reasons as for $F(x|y)$, we expect the flow only needs to learn and fill in the short-distance information in this setting. This is firstly useful for simplifying the parameterisation required for effectively learning this flow. Secondly, this suggests that training this flow does not require a particular distribution to be sampled for the coarse variables $y$: an optimal flow satisfies $\Delta W_t = \text{const.}$ for all $y$, so any distribution with sufficient support leads to the same minimiser. We thus advocate for the use of synthetic training data, which can be constructed more efficiently compared to sampling $y$ from a physical distribution.
Figure~\ref{fig:snf-scheme} schematically illustrates how the SNF transforms a fine-level configuration to match the long-range information from a corresponding coarse sample, in both the training and sampling settings.

\subsection{Learning the coarse distribution}
In principle, unbiased estimates for $p_c(y)$ obtained as above are sufficient to run MCMC to generate coarse samples $y$ using techniques such as pseudo-marginal Metropolis--Hastings~\cite{Kennedy:1985pg, Lin:1999qu, Beaumont:2003pmh, Andrieu:2009pmh}.
However, evaluating the Jarzynski estimate at every MCMC update for $y$ would be impractical, largely defeating the benefit of working with the faster-mixing coarse distribution in the first place. Instead, we advocate for parameterising a closed-form action $S_{\theta}(y)$ defining the sampling distribution
\begin{equation}
    q_{\theta}(y) = \exp(-S_{\theta}(y))/Z_{\theta} ,~~~~~Z_{\theta} = \int \mathcal{D}y~\exp(-S_{\theta}(y)) .
\end{equation}
The Jarzynski estimates can then be used as training data to tune its parameters $\theta$ so that $q_\theta(y) \approx p_c(y)$.
Energy matching provides a possible approach to perform this training, in which the absolute difference between $S_{\theta}(y)$ and $-\log(\hat{p}_c(y))$ is minimised. This global objective, however, does not distinguish between errors in the energy accumulated over different lattice sites, which can make training volume-sensitive and potentially noisier. In practice, a common alternative is to apply score-matching~\cite{hyvarinen2005estimation, Holland:2024muu, Holland:2025fsa, lempereur2026hierarchic}, in which the following loss function is the objective to be minimised:
\begin{equation}
    \label{eq:loss-sm}
    \mathcal{L}_{\rm SM} = \mathbb{E}_y[\lVert\nabla_y\log(p_c(y)) + \nabla_yS_{\theta}(y)\rVert^2] .
\end{equation}
Minimising this objective matches the local gradient of the action, or \emph{score}, between the learned action and the true coarse action.
To compute the gradient of $\log(p_c(y))$ required for this training procedure, one could
directly take the gradient of equation~\eqref{eq:action-coarse-v2}, $\nabla_y\log(p_c(y)) = -\mathbb{E}_{F(x|y)}[\nabla_yS(x|y)].$\footnote{This identity is closely related to the denoising score identity commonly used to train score-based diffusion models~\cite{Song:2021sbd}.} This expression can be estimated by sampling fine configurations using conditional MCMC. However, a lower-noise estimate can be obtained by instead leveraging the (flow-improved) Jarzynski equality, accumulating contributions to the score over the entire annealing path and using the learned flow to reduce noise in each step. 
First, notice that
\begin{equation}
    \log(p_c(y)) = \log(Z_1(y)/Z) = \log(Z_0(y)/Z) + \sum_t \log(Z_{t+\Delta t}(y)/Z_{t}(y)).
\end{equation}
The ratio inside the sum can be written in terms of equilibrium samples using the definitions in equations \eqref{eq:jarz-path} and \eqref{eq:snf-work}
\begin{equation}
    \frac{Z_{t+\Delta t}(y)}{Z_{t}(y)} =  \mathbb{E}_{F_{t}(x|y)}[e^{-\Delta W_{t}}].
\end{equation}
By taking the derivative of both sides (see Appendix~\ref{app:step-score} for a more detailed derivation), we end up with a way to estimate the gradient using a stepwise sum along the path 
\begin{equation}
    \label{eq:score-stepwise-actual}
    \begin{aligned}
        \nabla_y\log(p_c(y)) &= \sum_t\frac{\mathbb{E}_{F_t(x|y)}[\nabla_ye^{-\Delta W_{t}}]}{\mathbb{E}_{F_t(x|y)}[e^{-\Delta W_{t}}]} - \frac{{\rm Cov}_{F_t(x|y)}(e^{-\Delta W_{t}}, \nabla_y S_{t}(x^t|y))}{\mathbb{E}_{F_t(x|y)}[e^{-\Delta W_{t}}]}\\
       & \quad + \nabla_y\log(Z_0(y)).
    \end{aligned}
\end{equation}
The averages over $F_t(x|y)$ can be evaluated either by direct equilibrium sampling or using non-equilibrium sampling with weights applied as in equation \eqref{eq:non-eq-weights}.

In practice, the learned coarse probability $q_{\theta}(y)$ will never exactly match $p_c(y)$. This bias can be corrected by reweighting according to
\begin{equation}
    \mathbb{E}_{q_{\theta}(y)}[\mathcal{W}(y)O(y)] = \mathbb{E}_{p_c(y)}[O(y)], \qquad \mathcal{W}(y) = p_c(y)/q_{\theta}(y).
\end{equation}
A useful figure of merit for the learned distribution is then the variance ${\rm Var}_{q_{\theta}(y)}(\mathcal{W})$, which sets the quality of this estimate.
The efficiency of the reweighted estimates is captured most directly by the effective sample size (ESS) of the coarse model,
\begin{equation}
    {\rm ESS}_c = \frac{1}{{\rm Var}_{q_{\theta}(y)}(\mathcal{W}) + 1},
\end{equation}
which represents the fraction of samples that contribute meaningfully to the reweighted expectation value. 

\subsection{Sampling and reweighting strategies}
\label{subsect:sampling}
Supposing that we have obtained a reasonably good $q_{\theta}(y)$, we can use it to sample the coarse configurations $y$ and upscale them to fine configurations $x$, effectively inverting the RG transformation. Any bias in $q_\theta(y)$ can be corrected by the weights $\mathcal{W}$ as discussed above. Because $p_c(y)$ appears in the numerator of these weights, unbiased estimates of $\mathcal{W}$ can be obtained in practice by a small modification of the Jarzynski weights $w$, leading to
\begin{equation}
    \mathcal{W}(y) = \mathbb{E}_{\gamma}[\tilde{w}], \qquad \tilde{w} \equiv \frac{w \, Z_0(y) /\exp(-S_{\theta}(y))}{\mathbb{E}_{q_{\theta}(y)}[\mathbb{E}_{\gamma}[w] \, Z_0(y) /\exp(-S_{\theta}(y))]}.
\end{equation}
In the process, we can also use the fine configurations produced by the same sampling over \emph{non-equilibrium} trajectories $\gamma$ to directly compute reweighted and averaged observables using
eq.~\eqref {eq:non-eq-weights} to arrive at
\begin{equation}
    \mathcal{W}(y)O(y) \equiv \mathcal{W}(y)\mathbb{E}_{F(x|y)}[O(x)] = \mathbb{E}_{\gamma}[\tilde{w}O(x)] .
\end{equation}
Alternatively, we can opt to use the non-equilibrium samples only to compute the coarse weight and pair them with $\mathbb{E}_{F(x|y)}[O(x)]$ obtained from \textit{equilibrium} samples generated by conditional MCMC. This may be beneficial when the cost of measuring observables is high, so that weights can be made precise using many samples while measurements can be restricted to a small subset of independent, equilibrium samples $x$.

In both methods, the estimate's precision depends on the total variance of $\tilde{w}$, which can be decomposed into a contribution from the coarse reweighting factors and the conditional Jarzynski estimate as
\begin{align} \label{eq:var-decomp-1}
    {\rm Var}_{x,y}(\tilde{w}) = {\rm Var}_{q_{\theta}(y)}(\mathcal{W}) + \mathbb{E}_{q_{\theta}(y)}[{\rm Var}_{\gamma}(\tilde{w})].
\end{align}
In practice, it is useful to estimate weights (and potentially observables) using multiple conditional samples per coarse sample, which modifies eq.~\eqref{eq:var-decomp-1}.
Defining an estimator of the coarse weight using $n_x$ annealing trajectories as
\begin{equation}
    \hat{\mathcal{W}}_{(n_{x})} = \frac{1}{n_{x}}\sum_{i}\tilde{w}^{(\gamma_i)} ,
\end{equation}
the variance of this estimator becomes
\begin{equation} \label{eq:var-decomp-2}
    {\rm Var}_{q_{\theta}(y)}(\hat{\mathcal{W}}_{(n_{x})}) = {\rm Var}_{q_{\theta}(y)}(\mathcal{W}) + \frac{1}{n_{x}} \mathbb{E}_{q_{\theta}(y)}[{\rm Var}_{\gamma}(\tilde{w})] .
\end{equation}

Unsurprisingly, the effect of averaging $n_x$ trajectories is to reduce the noise contributed by the Jarzynski estimator of the weights, captured by the second term above. The variance of $\mathcal{W}$, on the other hand, is set by the level of agreement between the coarse model $q_\theta(y)$ and the true distribution $p_c(y)$.
As both ${\rm Var}_{q_{\theta}(y)}(\hat{\mathcal{W}}_{(n_{x})})$ and $ \mathbb{E}_{q_{\theta}(y)}[{\rm Var}_{\gamma}(\tilde{w})]/n_x$ can be separately estimated, eq.~\eqref{eq:var-decomp-2} also gives a way to isolate this coarse variance ${\rm Var}_{q_{\theta}(y)}(\mathcal{W})$ by subtracting the two. This decomposition provides a diagnostic of which aspect of the problem sets the level of noise, and ultimately the efficiency of the algorithm.
When the first term in eq.~\eqref{eq:var-decomp-2} dominates, it is most helpful to improve the quality of the coarse model; when the second term dominates, it is instead helpful to increase $n_x$, increase $n_{\rm step}$, or improve the learned SNF.
Assuming the learned models are fixed, it is natural to set $n_x$ such that 
the conditional contribution is reduced to a level similar to the coarse variance.
Returning to the dependence on $n_{\rm step}$, we can also predict the scaling based on the asymptotic behaviour given in equation~\eqref{eq:var-scaling}, from which we obtain the approximation
\begin{equation}
    \label{eq:var-estimate}
    {\rm Var}_{q_{\theta}(y)}(\hat{\mathcal{W}}_{(n_{x})}) \approx {\rm Var}_{q_{\theta}(y)}(\mathcal{W}) + \frac{1}{n_{x}} (1 + {\rm Var}_{q_{\theta}(y)}(\mathcal{W}))\left(e^{A/n_{\rm step}}-1\right) .
\end{equation}
These estimates allow us to systematically tune the sampling parameters while striking a balance between precision and resource usage.

\section{Implementation for the \texorpdfstring{CP$^{N-1}$}{CP(N-1)} non-linear sigma model}
\label{sec:cpn-impl}
We test the framework above using numerical simulations of the CP$^{N-1}$ non-linear sigma model in two dimensions. Below, we detail the setup of the target theory, RG transformations, flow and energy models, our training approach, and validation of the variance decomposition.

\subsection{Theory and RG transformation}
We focus on the formulation with quartic action~\cite{DiVecchia:1981eh}. The degrees of freedom in this theory are unit-normalised, complex vectors $x \in \mathbb{C}^N$, $x^\dagger x = 1$, and the action is defined by a nearest-neighbour interaction,
\begin{equation}
    S(x) = -\beta \, N \sum_{\left< rs \right>} |x_r^\dagger x_s|^2.
\end{equation}
The quartic action is convenient from the perspective of a learning problem, as it avoids the introduction of auxiliary gauge fields which would have to be treated specifically in our flow and action models. A defining feature of this theory is invariance under local U(1) transformations $x_r\rightarrow x_re^{-i\alpha_r}$. This becomes manifest when one introduces the traceless projector matrix $P_r = x_rx_r^{\dagger} - \mathbb{I}/N$, as it is by definition U(1) invariant and we can write $S(x)=-\beta N\sum_{\langle rs\rangle} {\rm Tr}(P_rP_s)+{\rm const}$. This matrix contains the invariant physical degree of freedom at each site.

We note that the CP$^1$ model with quartic action is exactly equivalent to the nearest-neighbour O(3) model~\cite{DiVecchia:1981eh}. This can be seen by writing $P_r = X_r^a\sigma^a/2$, where $\sigma^a$ are Pauli matrices and $X_r^a$ are components of an O(3) vector. Dropping the irrelevant constant, the CP$^1$ action can then be written as
\begin{align}
    S(x) &= -2\beta \sum_{\left< rs \right>} {\rm Tr}\left(P_rP_s\right)
= -\beta \sum_{\left< rs \right>}X_r^{T}X_s .
\end{align}

To define the RG transformation, we apply the general CP$^{N-1}$ blocking from Ref.~\cite{Burkhalter:1995dr}
\begin{equation}
    T(y|x) = \frac{1}{\mathcal{N}(x; \beta N\kappa)} \prod_r \exp\left(\beta N\kappa \sum_{s \in B_r} |y_r^\dagger x_s|^2\right) ,
\end{equation}
where $B_r$ indicates the $2\times2$ block of fine sites associated with coarse site $r$.
This blocking kernel reduces to the standard O(3) blocking for CP$^1$~\cite{Hasenfratz:1993sp}. The parameter $\kappa = 2$ is fixed based on indications that this leads to good locality in the O(3) fixed-point action~\cite{Hasenfratz:1993sp}.
The normalisation $\mathcal{N}(\cdot; \beta N\kappa)$ is explicitly computed in Appendix~\ref{app:blocking-normalization} and can be directly evaluated as a product over each block of the fine lattice. Note that this normalisation cannot be discarded when sampling from $F(x|y)$, since it provides part of the $x$ dependence in this distribution.

In order to study the dependence on lattice spacing and $N$, we apply our method to the following values of $\beta$ and $N$,
\begin{align*}
    N&=2:~~~~~\beta=1.4, 1.5, 1.6, 1.7, 1.8, 1.9,\\
    N&=3:~~~~~\beta=1.3, 1.4, 1.5, 1.6,\\
    N&=4:~~~~~\beta=1.2, 1.3, 1.4, 1.5.
\end{align*}
These parameters span a broad range of correlation lengths, from $\xi\simeq 3$ to 121 lattice units (see Table~\ref{tab:res-summary}), allowing us to test our method from very coarse to very fine lattices.
Comparing behaviour across different $N$ also validates the method, and targeting $N > 2$ is particularly interesting, as there is no efficient method to tackle critical slowing down for these theories yet.

\begin{figure}[!t]
    \centering
    \includegraphics{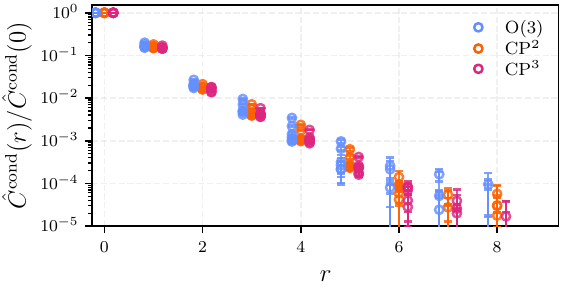}
    \caption{Normalised, mean-subtracted correlation function for conditional fine configurations sampled from different coarse configurations. The points for each theory correspond to two values of $\beta$ and three coarse distributions, as described in the main text.}
    \label{fig:rg-local}
\end{figure}

\subsection{Locality of the inverse RG distribution}
\label{subsect:locality}

The short-range correlation structure of $F(x|y)$ is a critical assumption in our method, allowing us to parameterise the SNF upscaling flow with a local network and to train using synthetic data in small volumes. To verify this statement for CP$^{N-1}$, we sample $x$ from the conditional distribution $F(x|y)$ for a small ensemble of different coarse samples $y$, measuring the correlation function $\hat{C}^{\rm cond}(r)$ over separation $r$ and the second-moment correlation length $\xi^{\rm cond}_{\rm 2nd}$.
We use the standard subtracted correlation function and second-moment correlation length definitions, defined below in eqs~\eqref {eq:obs-corr-leng} and \eqref{eq:obs-corr-func}. Crucially, however, the mean subtraction here must be performed using the conditional mean for \emph{each} coarse sample. This isolates the conditional fluctuations driving the structure of $F(x|y)$, rather than long-range correlations driven by the sampled $y$ configurations.
We also measure the integrated autocorrelation time $\tau_{\rm int}$ of the conditional action $S(x|y)$ to confirm the short mixing time of this distribution.

To provide a representative test, the coarse configurations are sampled according to three different probability distributions: the unit distribution where all sites share the same orientation, the uniform distribution, and the ground-truth distribution obtained by sampling fine configurations according to $p_f(x)$ directly, then applying the blocking kernel. We study both the smallest and largest coupling $\beta$ across the three $N$ values.
For each distribution, we sample five coarse samples and measure $10^5$ fine samples for each of them. The correlation functions in Figure~\ref{fig:rg-local} confirm that the sampled $F(x|y)$ distributions exhibit short-ranged correlations in all cases.
This result is also consistent with the correlation lengths presented in Table~\ref{tab:short-correlation-xi-iat}, which are all within $0.4$--$0.5$ lattice units. The samples also exhibit a short autocorrelation time, which ranges between $ 1$ and $ 15$ Hybrid Monte Carlo (HMC) updates, confirming that the fine configurations mix fairly quickly. This reinforces the perspective that estimating or sampling effectively from the coarse distribution $p_c(y)$ is the difficult part of the RG sampling framework, while obtaining equilibrium conditional samples for upscaling is efficient and straightforward.

\begin{table}[t]
\centering
\setlength{\tabcolsep}{2pt}
\begin{tabular}{cc @{\hspace{0.75cm}} ccc @{\hspace{0.75cm}} ccc}
\toprule
 & & \multicolumn{3}{c@{\hspace{0.75cm}}}{$\xi_{\rm 2nd}^{\rm cond}$} &
     \multicolumn{3}{c}{$\tau_{\rm int}$} \\
Theory & $\beta$ & unit & unif. & g.t. & unit & unif. & g.t. \\
\midrule
\multirow{2}{*}{O(3)} & $1.4$ & $0.4$ & $0.5$ & $0.5$ & $8$ & $15$ & $12$ \\
     & $1.9$ & $0.4$ & $0.5$ & $0.5$ & $5$ & $11$ & $6$ \\
\midrule
\multirow{2}{*}{CP$^2$} & $1.3$ & $0.4$ & $0.5$ & $0.5$ & $2$ & $4$ & $3$ \\
       & $1.6$ & $0.5$ & $0.5$ & $0.5$ & $1$ & $3$ & $2$ \\
\midrule
\multirow{2}{*}{CP$^3$} & $1.2$ & $0.4$ & $0.5$ & $0.4$ & $2$ & $3$ & $3$ \\
       & $1.5$ & $0.4$ & $0.5$ & $0.5$ & $1$ & $3$ & $2$ \\
\bottomrule
\end{tabular}
\caption{Conditional second-moment correlation length and the integrated autocorrelation time of the conditional action measured using coarse samples from unit, uniform (unif.), and ground truth (g.t.)\ distributions. Autocorrelation times are rounded to whole numbers; uncertainties are smaller than the last digit for all entries.}
\label{tab:short-correlation-xi-iat}
\end{table}

\subsection{Stochastic normalising flow setup}
We define the annealing path for training an SNF model and obtaining Jarzynski estimates as the simple linear path,
\begin{equation}
    S_t(x|y) = tS(x|y), 
\end{equation}
effectively setting the uniform distribution with $Z_0 \equiv {\rm const.}$ as a prior for $x$. We then choose to parameterise the flow transformations of the SNF by a continuous vector field $G_\theta\equiv G_\theta(x,y,t)$, where each lattice site is evolved numerically from $t_i$ to $t_{i+1}$ according to
\begin{equation}
    \dot{x}_r(t) = G_{\theta, r}(x(t), y, t) ,
\end{equation}
and the drift $G_{\theta,r}$ driving this evolution takes values in the tangent space at $x_r(t)$. The logarithm of the Jacobian's determinant is then given by
\begin{equation}
    \log(J_t(x|y)) = \int_{t_i}^{t_{i+1}} dt~\nabla \cdot G_{\theta}(x(t), y, t) .
\end{equation}
During evaluation, the vector field is integrated using a Runge--Kutta integrator on the CP$^{N-1}$ manifold with five integration steps (see e.g.~\cite{Engel:2011re} for the Euler version).

Working with a continuous flow has the benefit of allowing the training and sampling step sizes to be varied independently. On the other hand, any integrator errors in evolving samples or evaluating the log-Jacobian factor introduce a systematic error. In practice, our final estimates are based on small enough annealing steps $\Delta t$ that the Runge--Kutta integrator errors are well below the statistical uncertainties.

\subsection{Flow architecture and training}
The flow network consists of preprocessing blocks followed by a residual multilayer perceptron (MLP) and an output head. At each site $r$, the preprocessing blocks form linear combinations of degrees of freedom in each $K\times K$ patch of the lattice, denoted respectively by $c_{\theta,r}^x$ and $c_{\theta,r}^y$ for the fine and coarse samples. For the fine block, this step excludes the centre site $x_r$, while the coarse block includes the whole patch. For CP$^{N-1}$, the degrees of freedom used as inputs at this step are first expressed through the local $U(1)$-invariant projector matrices $P_r$. The time coordinate $t$ is also passed as input through a time-embedding network, which maps it non-linearly into a higher-dimensional vector $c_{\theta}^t$. Together with a learned time embedding, these vectors are concatenated into
\begin{equation}
    c_{\theta,r} \equiv \{c^x_{\theta, r},c_{\theta, r}^y, c_{\theta}^t\},
\end{equation}
which is processed further by a residual MLP block. The residual MLP output $h_{\theta,r}$ is then combined with the fine centre site $x_r$ and time $t$ to produce a vector output $g_{\theta,r} \equiv g_{\theta, r}(h_{\theta, r}, x_r, t)$. This is then projected to the tangent space to obtain
\begin{equation}
    G_{\theta, r} = g_{\theta, r} - (x_r^{\dagger}g_{\theta, r})x_r .
\end{equation}
A schematic view of the network is illustrated in Figure~\ref{fig:flow-net}, and more details are discussed in Appendix~\ref{app:model-arch}.

Evaluating the drift by local computation over patches makes the drift translationally equivariant and computationally efficient.
The use of a fixed local patch ensures that the divergence can be evaluated in O(V) time by differentiating through the local network for each site. Excluding the centre site during preprocessing allows the entire preprocessing and residual MLP to be excluded from the divergence calculation, accelerating this step significantly. Passing U(1)-invariant features during the preprocessing also reduces the symmetry structure that must be learned by the subsequent blocks.

\begin{figure}[!t]
\centering
\includegraphics{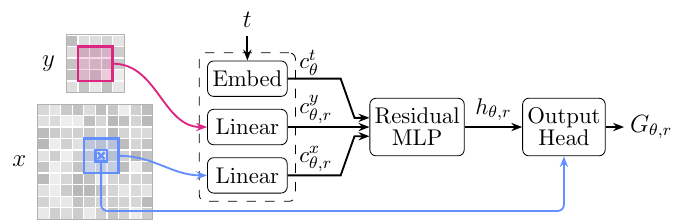}
\caption{A schematic view of the flow network.}
\label{fig:flow-net}
\end{figure}

The flow is trained such that the transport follows the sequence of actions $S_t(x|y)$ as closely as possible. In practice we take the condition of minimising the variance of $\Delta W_t$ increments to the infinitesimal time-step limit.
Taking the limit $\Delta t \rightarrow 0$, the weight increment between each annealing step can be written as
\begin{equation}
    \zeta(x, y, t) \equiv \frac{dW}{dt}\Big|_{x, y} = \partial_tS_t - \nabla \cdot G_{\theta}+G_{\theta}\cdot\nabla S_t\Big|_{x, y}.
\end{equation}
Minimising ${\rm Var}(w)$ is equivalent to minimising ${\rm Var}(W)$, or in this case, ${\rm Var}({\zeta})$, which can be done using the physics-informed neural network (PINN) loss (e.g.\ see~\cite{Bacchio:2023all, Albergo:2024trn})
\begin{equation}
    \mathcal{L}_{\rm PINN} = \frac{1}{V}\int dt\ \mathbb{E}_{y}[{\rm Var}_x(\zeta)].
\end{equation}
Despite its simplicity, the PINN loss suffers from a similar issue to the energy-matching loss considered for coarse-model training: it is expressed as a variance of a global weight factor which couples noise and gradient signals between all sites of the training lattice. Moreover, the PINN loss requires a mean subtraction, which either involves a fluctuating sample mean or using an additional learned component.
We circumvent these issues by instead minimising the (continuous-time) path gradient loss~\cite{vaitl2022path,Abbott:2026ylv}
\begin{equation} \label{eq:pg-loss}
    \mathcal{L}_{\rm PG} = \frac{1}{V}\int dt\ \mathbb{E}_{x,y}[G_{\theta}\cdot\nabla\mathring{\zeta}] ,
\end{equation}
where $\mathring{\zeta}$ indicates that the gradients with respect to the network parameters are not propagated through it. One can show using an integration by parts that this loss produces the same gradient as the PINN loss~\cite{Abbott:2026ylv}, though the noise in finite-sample estimates of these gradients is in general different. Note also that only the gradients agree, while the central value of the path gradient loss is not directly related to the training goal; we therefore use the PINN loss to monitor the training progress. Both losses are volume-normalised to give fair comparisons and consistent training behaviour across different volumes.

\begin{figure}[!t]
\centering
\includegraphics{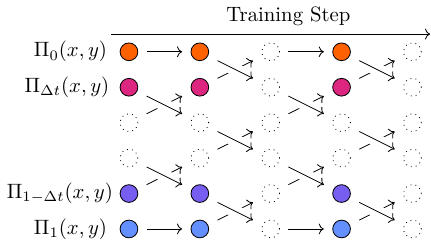}
\caption{Illustration of the replica-exchange ladder used for providing training data.}
\label{fig:flow-train}
\end{figure}

Minimising eq.~\eqref{eq:pg-loss} requires sampling fine and coarse training data along the full annealing path. In this work, we obtain this training data using a persistent replica-exchange ladder containing a pair of $\{x,y\}_{t}$ at each $t$ along the ladder~\cite{Hukushima:1995rtf}. This approximates the $t$ integral by a finite sum and the expectation value by a sample mean.
We use a synthetic distribution $\rho(y)$ to generate coarse configurations at $t=0$ and define the ladder of intermediate distributions according to
\begin{equation}
    \Pi_t(x,y) \propto \rho(y)\exp(-S_t(x|y)) .
\end{equation}
We initialise all states in the ladder according to $\Pi_0(x,y)$. Then, at each training step, the zeroth replica is refreshed from the base distribution, with $x$ drawn uniformly and $y$ sampled according to $\rho(y)$. At the same time, the other replicas undergo conditional HMC updates on $x$ targeting $S_{t}(x_{t}|y_{t})$. A Metropolis swap is then proposed alternatingly between neighbouring chains, with the acceptance probability
\begin{equation}
    P(\{x,y\}_{t}\leftrightarrow \{x,y\}_{t+\Delta t}) = {\rm min}(1, \exp(\Delta t[S(x_{t+\Delta t}|y_{t+\Delta t}) - S(x_{t}|y_{t})])).
\end{equation}
This procedure is illustrated in Figure~\ref{fig:flow-train}. It is important to note that $\Pi_t(x,y)$ is not exactly normalised, resulting in coarse configurations along the ladder following a modified marginal distribution proportional to $\rho(y)Z_t(y)$.
Because the normaliser $Z_t(y)$ is not known a priori, we have no way to initialise chains to this marginal distribution, which leads to thermalisation artefacts at the start of each training segment, as all chains relax from the initial distribution $\rho(y)$ to their respective marginals.
Because the training uses synthetic data regardless, we do not expect this to significantly modify training dynamics, and in fact see that there are no significant issues caused by this feature except for transient spikes in the measured evaluation loss.
A generalised version of the coarse learning procedure could be considered in which the whole sequence $Z_t(y)$ is learned instead of only $Z_1(y) = p_c(y)$, allowing this thermalisation period to be removed; we leave this possibility for future work.

To verify that synthetic distributions provide the necessary support to train the model, we compare training using four choices of synthetic distributions: unit, uniform, and ground-truth distributions defined as in Section~\ref{subsect:locality}, and a cooled distribution. The cooled configurations are obtained by applying a parity-alternating update that transforms each spin to minimise the local energy conditioned on neighbours at each step. For our models, each update is performed according to~\cite{Michael:1994rt}
\begin{equation}
    \label{eq:cool-cp}
    x_r' = \frac{\sum_{\langle s r \rangle} (x_sx_s^{\dagger})x_r}{|\sum_{\langle s r \rangle} (x_sx_s^{\dagger})x_r|};~~~~~~X'_r = \frac{\sum_{\langle s r\rangle}X_s}{|\sum_{\langle s r\rangle}X_s|}
\end{equation}
where the sum over $\langle sr \rangle$ enumerates all neighbours $s$ of the site $r$. In our case, the number of cooling steps is picked uniformly randomly between 1 and 4.
All synthetic distributions demonstrate nearly identical training dynamics, with effective convergence to small values of the training loss over time.
A more useful comparison is evaluation of the final model produced by each method on a consistent set of $y$ samples, presented in Table~\ref{tab:o3-training-distribution-ess}. We observe that the model trained on the unit distribution does not generalise to physical coarse configurations, while all other models are able to generalise well.
In practice, cooled and uniform distributions are more convenient to train with, as they are trivial to sample in a volume-independent way. Here, we choose the cooled distribution throughout our training setup, while noting that uniform distributions might also offer an advantage for training future models.

\begin{table}[!t]
\centering
\setlength{\tabcolsep}{6pt}
\begin{tabular}{cc @{\hspace{0.75cm}} cccc}
\toprule
 && \multicolumn{4}{c@{\hspace{0.75cm}}}{$10^5 \cdot \mathbb{E}_y[\mathrm{Var}_{\gamma}(W)]/V$} \\
Theory & $\beta$ & unit & cooled & uniform & g.t. \\
\midrule
O(3) & $1.4$ & $2900(100)$ & $4.4(2)$ & $0.87(3)$ & $1.74(7)$ \\
O(3) & $1.9$ & $2600(100)$ & $2.8(1)$ & $1.28(6)$ & $1.36(9)$ \\
\bottomrule
\end{tabular}
\caption{Conditional variance for O(3) flow models trained with unit, cooled, uniform, or ground truth (g.t.)\ coarse-field distributions, evaluated on 16 independent ground-truth coarse fields.}
\label{tab:o3-training-distribution-ess}
\end{table}

\begin{figure}[!t]
    \centering
    \includegraphics{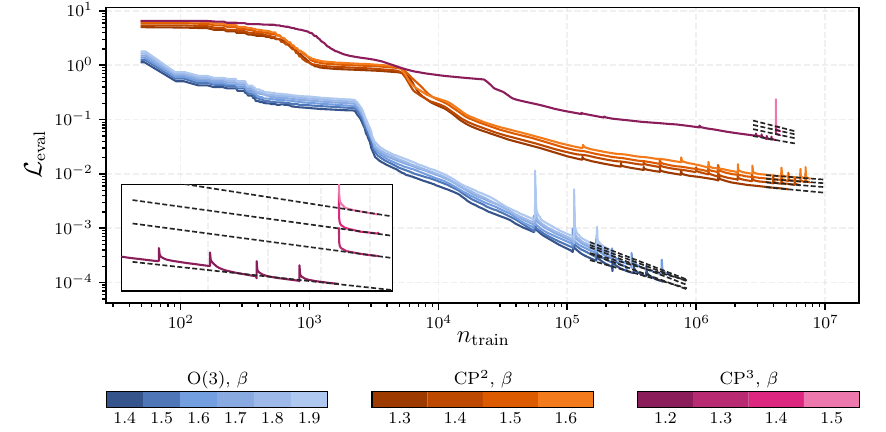}
    \caption{The moving average of evaluation loss as a function of training steps for different theories and couplings. The dashed lines indicate a power-law fit on the measured loss over the three training segments for each model. The inset shows loss curves for CP$^{3}$ models, where the $\beta=\{1.3,1.4,1.5\}$ models are initialised using the model trained at $\beta=1.2$.}
    \label{fig:train-cp2}
\end{figure}

\subsection{Flow training dynamics and performance}
Training the final flow models for each value of $N$ and $\beta$ is carried out in a sequence of 24-hour segments, where each subsequent segment resumes the optimiser checkpoint of the previous one. The flow for each theory target is trained using data produced with replica exchange over 200 chains, with multiple replica ladders maintained in parallel to support distributed and batched optimisation of the model. Replica exchange sampling uses two HMC trajectories between each swap attempt, using trajectory length $\tau = 0.5$ and ten leapfrog steps. The HMC acceptance produced using this setup varies between 80--90$\%$, while the swap acceptance is maintained between 70--80$\%$. Training loss is accumulated across all replica ladders in the batch after each swap proposal. Batches of 32 replica ladders are used for $N=3,4$, while for $N=2$, 32 replica ladders are used for the first four training segments, then 64 replica ladders are used for the remaining segments. After taking the gradient of the sampled loss function, model parameters are updated using the Adam optimiser~\cite{kingma2014adam} with a fixed learning rate of $3\times 10^{-4}$. Progress is monitored by measuring the evaluation loss every 100 sweeps.

Figure~\ref{fig:train-cp2} summarises the training progress across all theories and target parameters.
Generally, the evaluation loss decreases non-linearly in the beginning and stabilises into a power law $\propto 1/n^{\alpha}$ at a large number of training steps. This indicates that the network has sufficient expressivity to learn the upscaling transformation and provides an empirical guide for training future networks. We observe no unexpected behaviour from training on different $N$ and $\beta$; the more challenging targets only exhibit slightly higher loss at fixed training time. The differences in final model quality are much smaller than the relevant differences in correlation lengths, suggesting that this effect is better described by the difference in the short-distance coupling strength, rather than any long-range correlation structure of the theory.
The figure also demonstrates the transient peaks in the evaluation loss, consistent with the thermalisation of the marginal coarse distribution, as discussed in the previous subsection.

We find that once trained on a certain value of $\beta$, the trained network parameters can be used to effectively initialise the training at different values of $\beta$. This is demonstrated in the CP$^3$ case, where an initial long training is carried out only on $\beta=1.2$, and the networks for higher $\beta$ values are trained for a single 24-hour segment after initialising their parameters from the $\beta=1.2$ model. These networks start at loss values already close to the final $\beta=1.2$ state and exhibit the capability to be trained further.
This allows concentrating the main training cost on one value of $\beta$ before transferring the network to similar values of the coupling. More generally, it motivates training a single $\beta$-conditioned model across multiple targets, potentially replacing separate networks with a shared interpolation in $\beta$.

\begin{figure}[!t]
    \centering
    \includegraphics{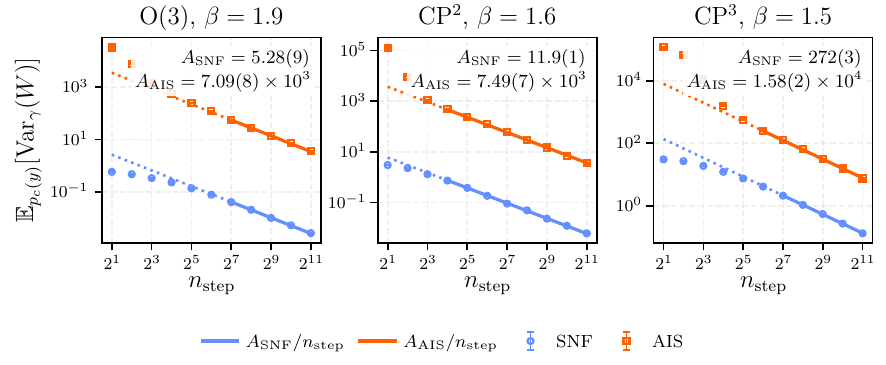}
    \caption{Variance of the log-weights as a function of the number of annealing steps for samples generated using SNF and AIS. The comparison uses measurements for the largest coupling across all three theories.}
    \label{fig:flow-qual}
\end{figure}

To verify that the trained flows reduce the conditional variance and improve efficiency, we compare AIS and SNF on 32 samples $y$ drawn from the ground truth distribution. We compare both methods for a range of choices for the number of annealing steps used to estimate $p_c(y)$. For each $y$, we sample 100 fine samples and measure ${\rm Var}_\gamma(W)$. At each step, SNF is performed by applying the flow followed by one MCMC update, while AIS is performed using five MCMC updates. The MCMC update is performed according to the HMC setup for the final sampling detailed in Section~\ref{sec:results}. Figure~\ref{fig:flow-qual} demonstrates that the trained flows reduce the variance by one to three orders of magnitude, as shown by the fitted constant $A$ following equation \eqref{eq:var-scaling}. This also confirms that both AIS and SNF follow the same predicted scaling at large enough $n_{\rm step}$.

\subsection{Learning the coarse action}
\begin{figure}[!t]
    \centering
\includegraphics{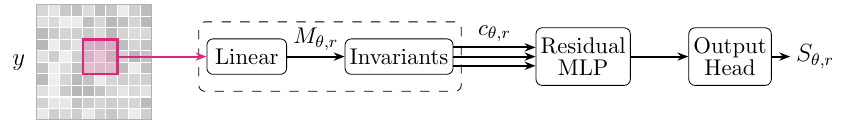}
    \caption{Sketch of the coarse action network.}
    \label{fig:coarse-arch}
\end{figure}
The network for the coarse action $S_\theta(y)$ consists of two components: a preprocessing block and an MLP, as shown in Figure~\ref{fig:coarse-arch}. At each site $r$, the first step of the preprocessing block forms linear combinations of the U(1)-invariant projectors within a $K\times K$ patch around the site,
\begin{equation}
    M^i_{\theta, r} = \sum_s \theta^i_{s}P_{r+s} .
\end{equation}
Under a global SU$(N)$ rotation by $U$, these matrices transform as $M \to U M U^\dagger$. The second step of the preprocessing block therefore constructs the following vector of SU$(N)$-invariant terms,
\begin{equation}
    c_{\theta, r} = \{{\rm Tr}(M^2), {\rm Tr}(M^3), {\rm Tr}(M^4)\} .
\end{equation}
The quadratic traces contain weighted pair interactions which include bond-like terms $|x_r^{\dagger}x_s|^2$, whereas the cubic and quartic traces supply closed three- and four-site contractions, which include triangle and rectangle loops and other higher-order terms. Afterwards, these invariant inputs are passed for each site to the output MLP block, producing a scalar action density. Summing these densities over sites gives the coarse action $S_{\theta}(y)$. Additional details on the networks are provided in Appendix~\ref{app:model-arch}.

\begin{figure}[!t]
    \centering
    \includegraphics{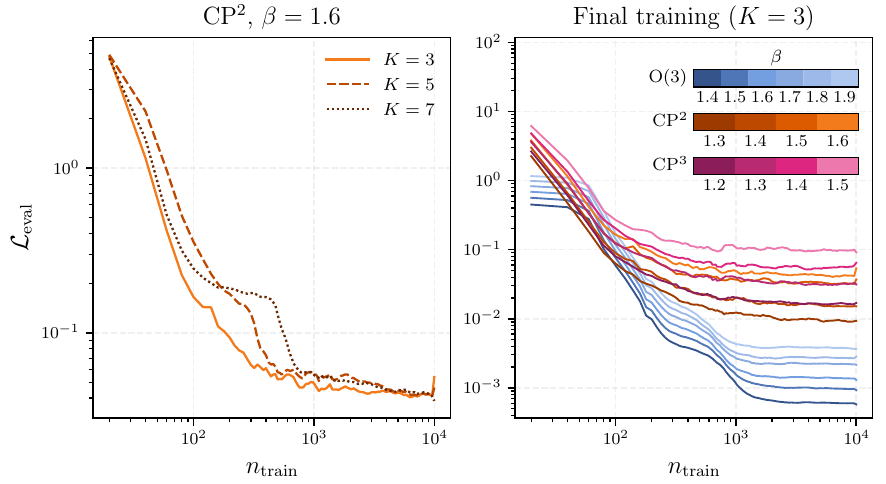}
    \caption{Left: moving average of the evaluation loss for models with different patch sizes; all models converge to a similar plateau value of the loss. Right: moving average of the evaluation loss during the final coarse action training for all targets.}
    \label{fig:train-coarse}
\end{figure}

Similar to the flow network, this architecture also preserves translation invariance and allows an expressive yet localised parametrisation of the coarse action. For the final run, we choose to take a patch size $K=3$ since the model trained using this value produces a final evaluation loss that is comparable to that of models trained using larger patch sizes, as shown in Figure~\ref{fig:train-coarse}. In fact, we find that the larger patch sizes appear to converge somewhat slower to the same final plateau value of the loss, perhaps due to the increased complexity of the parameterisation. At the same time, this suggests that the blocked action is highly localised at this level of precision, which is consistent with choosing a blocking kernel that is expected to lead to a local fixed point action.

The coarse network is trained using the score-matching objective in eq.~\eqref{eq:loss-sm}, estimated using the stepwise estimator in eq.~\eqref{eq:score-stepwise-actual}. We have explored training with a variety of values of $n_{\rm step}$, ultimately finding that training using $n_{\rm step} = 1$ provides the most effective trade-off between precision and computational cost. In this setting, the score estimate is just provided by a deterministic flow transformation which acts as a control variate to reduce noise relative to the naive estimator.
The score used for training is produced by sampling four fine configurations for each coarse sample.
As the score estimate produced by this cheap protocol is noisy, we monitor the training progress by evaluating the loss on evaluation datasets generated using 100 annealing steps and 256 fine samples for each coarse one\footnote{The evaluation score is computed using only the first term in eq.~\eqref{eq:score-stepwise-actual}. Empirically, we found that it only marginally modifies our training loss by $3$--$4\%$ for $n_{\rm step} >1$.}. The learning rate is set to $7\times 10^{-4}$, and the training is performed for 10000 steps for all $N$ and $\beta$. 

The evaluation loss curves over training are presented for all targets in Figure~\ref{fig:train-coarse}. We observe that the loss decreases steadily in the early part of the training, but reaches a plateau after around 2000 steps. This likely hints that the coarse action parameterisation has not been able to capture the full form of $p_c(y)$. There is also a decreasing trend in final precision across $\beta$, similar to the upscaling flow results, which indicates that the uncaptured terms might exhibit some sort of scaling with the coupling strength. In a future focused study, it would be interesting to distinguish whether the plateau should be attributed to model flexibility or training dynamics, such as a floor set by the noise of the Jarzynski estimates.

\subsection{Variance decomposition}
\begin{figure}[!t]
    \centering
    \includegraphics{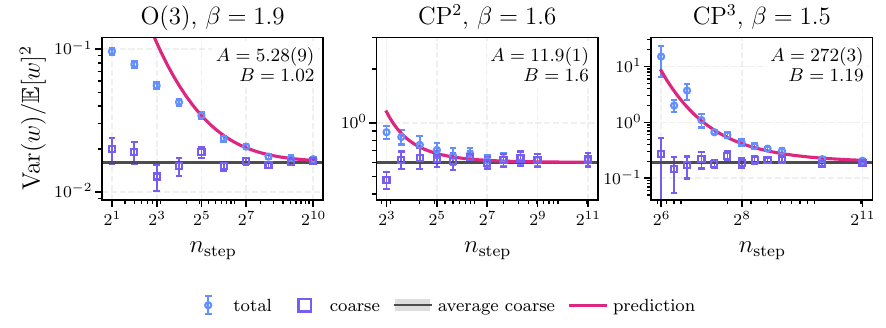}
    \caption{Relative weight variance as the number of annealing steps is increased. The prediction lines follow eq.~\eqref{eq:var-estimate} with $B=1+{\rm Var}_{q_{\theta}(y)}(\mathcal{W})$ and $A$ obtained from the fits in Figure ~\ref{fig:flow-qual}.}
    \label{fig:rel-weight}
\end{figure}

We finally verify the variance scaling relation with $n_{\rm step}$ given in equation~\eqref{eq:var-estimate} at the largest $\beta$ for each $N$.  The calculation is performed using a fixed $32^2$ lattice geometry. We sample 1024 coarse configurations and generate 10 SNF trajectories for each coarse sample using $n_{\rm step} \in [2, 2048]$. Figure~\ref{fig:rel-weight} shows that the coarse variance obtained through subtracting conditional contributions from the total variance agrees well with the asymptotic value reached for large values of $n_{\rm step}$ in this comparison.
In turn, we can also use this value of coarse variance, together with the volume-dependent constant $A$ obtained from the fit in Figure~\ref{fig:flow-qual}, to correctly predict the sub-leading behaviour of the total variance at large values of $n_{\rm step}$, as illustrated by the solid purple line in the figure. We emphasise that this curve is not fitted to any data from this study, and is instead a pure prediction from the earlier annealing scaling measurements and from the coarse variance which can be measured from small-$n_{\rm step}$ simulations. This result provides strong evidence that equation~\eqref{eq:var-estimate} can be reasonably used to guide the choice of $n_{\rm step}$ and $n_x$ when performing SNF sampling at scale.

\section{Results}
\label{sec:results}
To evaluate the trained models in a realistic setup, we use them to sample fine configurations across different theory parameters on a line of constant physics, by choosing target lattice geometries $V_{\rm fine} = L^2$ such that $\xi/L\simeq 0.25$. The fine target correlation lengths are reported in Table~\ref{tab:res-summary}, together with the fine volumes $V_{\rm fine} \simeq (4\xi)^2$. Both equilibrium and non-equilibrium sampling are performed and compared against reference ensembles generated using standard MCMC. 

\subsection{Sampling}
\begin{figure}[!t]
    \centering
    \includegraphics{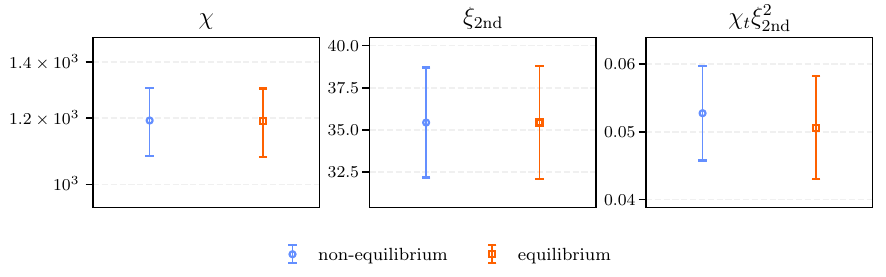}
    \caption{Comparison of the magnetic susceptibility, second-moment correlation length, and topological susceptibility computed using equilibrium and non-equilibrium samples for CP$^2$ with $\beta=1.6$.}
    \label{fig:obs-compare}
\end{figure}

We first sample coarse ensembles at half the lattice size of the fine target. For each target, we run HMC on 128 independent chains and save 8 configurations per chain, separated by a certain number of skips $n_{\rm skip}$ such that the coarse configurations are roughly decorrelated. This produces 1024 coarse samples. Each sample is then used first for conditional SNF sampling, giving reweighting factors and non-equilibrium observable estimates; the same samples are then used for conditional equilibrium sampling according to $F(x|y)$ for equilibrium observable estimates, which are reweighted using the same SNF weights. In both cases, we measure ten fine configurations per coarse sample, yielding 10240 fine configurations in total. Unbiased equilibrium and non-equilibrium estimates are compared for an example value of $\beta$ in Figure~\ref{fig:obs-compare}, showing that their results are nearly identical in precision and accuracy. We focus for the remainder of this work on the non-equilibrium estimates. 

For non-equilibrium sampling, the fine configurations are generated by 10 independent SNF trajectories, using $n_{\rm step} = 150$ for O(3) and $n_{\rm step} = 400$ for CP$^2$ and CP$^3$. For the equilibrium method, we initialise the fine configurations using a short flow trajectory with 20 annealing steps, rethermalise with HMC targeting the conditional action, and subsequently save ten configurations separated by a few updates. The expectation values of the observables generated by these methods are compared with those computed from a reference ensemble of uncorrelated configurations with the same number of saved configurations, generated by saving 80 configurations from each of 128 independent chains. The reference ensembles for CP$^2$ and CP$^3$ are generated using standard HMC, whereas the O(3) ensemble is generated using the Swendsen--Wang cluster algorithm~\cite{Swendsen:1987ce,Wolff:1988uh}. The details of the MCMC setup are shown in Table~\ref{tab:hmc_setup}. The leapfrog step size, obtained by taking the ratio of the trajectory length $\tau$ and the number of leapfrog steps $n_{\rm leap}$, is chosen uniformly across $\beta$ such that the acceptance rate on the hardest target remains stable. The same also applies to both the number of thermalisation steps $n_{\rm thm}$ and the distance between MCMC measurements $n_{\rm skip}$.   

\begin{table}[t]
  \centering
  \setlength{\tabcolsep}{2pt}
  \begin{tabular}{c @{\hspace{0.75cm}} cccc @{\hspace{0.75cm}} cccc @{\hspace{0.75cm}} cccc}
    \toprule
    & \multicolumn{4}{c@{\hspace{0.75cm}}}{Coarse}
    & \multicolumn{4}{c@{\hspace{0.75cm}}}{Upscaling}
    & \multicolumn{4}{c}{Reference} \\
    Theory
    & $\tau$ & $n_{\rm leap}$ & $n_{\rm skip}$ & $n_{\rm thm}$
    & $\tau$ & $n_{\rm leap}$ & $n_{\rm skip}$ & $n_{\rm thm}$
    & $\tau$ & $n_{\rm leap}$ & $n_{\rm skip}$ & $n_{\rm thm}$ \\
    \midrule
    O(3)
    & 1.0 & 20 & 3000 & 20000
    & 0.5 & 20 & 24& 1000
    & $-$& $-$& 300& 1000 \\
    CP$^2$
    & 1.0 & 100 & 80  & 1000
    & 0.5 & 25  & 10  & 250
    & 1.0 & 375 & 500 & 5000 \\
    CP$^3$
    & 0.5 & 80  & 300 & 4000
    & 0.2 & 10  & 10  & 250
    & 1.0 & 375 & 500 & 5000 \\
    \bottomrule
  \end{tabular}
  \caption{MCMC setup for various sampling phases.}
  \label{tab:hmc_setup}
\end{table}

The ESS for fine samples produced using the non-equilibrium method is presented in Table~\ref{tab:res-summary}, together with the estimates for the ESS of the coarse model obtained by subtracting the fine-sample noise. Generally, coarse and fine ESS agree with each other at smaller $\beta$, indicating that the conditional variance is below the level of the coarse variance in those regimes. This agreement deteriorates as $\beta$ increases, mainly due to both the increasing number of lattice sites and the marginally poorer flow models as $\beta$ is increased. Ultimately, the full ESS can always be further improved by increasing $n_x$ or $n_{\rm step}$, while the ceiling is set by $\mathrm{ESS}_c$ in all cases. Because this sets the best possible scaling, we isolate how well the coarse models are performing in capturing the local energy by considering the volume-normalised combination $-\log({\rm ESS_c})/V_{\rm coarse}$, where $V_{\rm coarse}=V_{\rm fine}/4$; this removes the trivial scaling of the ESS due to volume factors. This quantity is shown in the last column, where we find that the ratio is relatively constant for O(3) and CP$^3$, while for CP$^2$ the local model quality decreases at the larger values of $\beta$. This may be due to simple variations during training, but requires further investigation to understand systematically.

\begin{table*}[t]
\centering
\begin{tabular}{ccccccc}
\toprule
Theory & $\beta$ & $\xi$ & $V_{\rm fine}$ &
$\mathrm{ESS}$ & $\mathrm{ESS}_{\rm c}$ &
$-\log(\mathrm{ESS}_{\rm c})/V_{\rm coarse}$ \\
\midrule
O(3) & 1.4 & $6.90(1)$  & $28^2$  & $0.968(1)$ & $0.971(1)$ & $1.52(4)\!\times\!10^{-4}$ \\
O(3) & 1.5 & $11.09(2)$ & $44^2$  & $0.939(3)$ & $0.951(3)$ & $1.04(8)\!\times\!10^{-4}$ \\
O(3) & 1.6 & $19.07(6)$ & $76^2$  & $0.80(1)$ & $0.83(1)$ & $1.28(8)\!\times\!10^{-4}$ \\
O(3) & 1.7 & $34.57(7)$ & $140^2$ & $0.47(2)$ & $0.57(2)$ & $1.16(8)\!\times\!10^{-4}$ \\
O(3) & 1.8 & $64.78(15)$ & $256^2$ & $0.05(5)$ & $0.34(7)$ & $6.6(1.3)\!\times\!10^{-5}$ \\
O(3) & 1.9 & $121.2(6)$ & $512^2$ & $0.009(4)$ & $-$ & $-$ \\
\midrule
CP$^2$ & 1.3 & $5.15(2)$  & $20^2$  & $0.9750(6)$ & $0.9885(5)$ & $1.15(5)\!\times\!10^{-4}$ \\
CP$^2$ & 1.4 & $9.07(4)$  & $36^2$  & $0.914(2)$  & $0.956(2)$ & $1.39(7)\!\times\!10^{-4}$ \\
CP$^2$ & 1.5 & $17.69(9)$ & $72^2$  & $0.34(2)$ & $0.41(3)$ & $6.90(53)\!\times\!10^{-4}$ \\
CP$^2$ & 1.6 & $35.28(11)$ & $140^2$ & $0.012(3)$ & $0.019(7)$ & $8.08(75)\!\times\!10^{-4}$ \\
\midrule
CP$^3$ & 1.2 & $3.50(1)$ & $14^2$  & $0.768(7)$  & $0.890(7)$ & $2.36(15)\!\times\!10^{-3}$ \\
CP$^3$ & 1.3 & $6.42(2)$ & $26^2$  & $0.43(4)$ & $0.79(2)$ & $1.36(17)\!\times\!10^{-3}$ \\
CP$^3$ & 1.4 & $13.13(6)$ & $52^2$  & $0.03(2)$ & $0.14(7)$ & $2.95(81)\!\times\!10^{-3}$ \\
CP$^3$ & 1.5 & $27.4(6)$  & $110^2$ & $0.001(4)$ & $-$ & $-$ \\
\bottomrule
\end{tabular}
\caption{Summary of sampling targets and measured effective sample sizes across all parameters studied. Correlation lengths for O(3) $\simeq$ CP$^1$ are reproduced from Ref.~\cite{Wolff:1989hv}, while the rest are evaluated using HMC as detailed above.
}
\label{tab:res-summary}
\end{table*}

\subsection{Observables}
\label{subsect:res-obs}
We compare our model samples against the reference ensemble by measuring three observables: magnetic susceptibility $\chi$, second-moment correlation length $\xi_{\rm 2nd}$, and topological susceptibility $\chi_t$. The first two are defined as
\begin{equation}
    \label{eq:obs-corr-leng}
    \chi = \langle \tilde{C}(0,0) \rangle, \qquad \xi_{\rm 2nd} = \frac{1}{2\sin(\pi/L)}\sqrt{\frac{\langle \tilde{C}(0,0) \rangle}{\langle \tilde{C}(1,0) \rangle}-1} ,
\end{equation}
where $\tilde{C}(k)$ are the Fourier components of the correlation function
\begin{align}
    \label{eq:obs-corr-func}
    \tilde{C}(k) = \sum_{r} e^{-2\pi ik\cdot r / L}C(r), \qquad C(r) = \frac{\sum_s{\rm Tr}((P_s-\langle P_{s}\rangle)(P_{s+r}-\langle P_{s+r}\rangle))}{V(1-1/N)} .
\end{align}
Topological charge in the O(3) model is measured following the geometrical definition in Ref.~\cite{Berg:1981er}
\begin{equation}
    Q = \frac{1}{4\pi} \sum_r \left[\Omega(X_r,X_{r+\mu},X_{r+\mu+\nu}) + \Omega(X_r,X_{r+\mu+\nu},X_{r+\nu})\right] ,
\end{equation}
where
$\Omega(a,b,c)=2\arctan(\tfrac{a\cdot(b\times c)}{1+a\cdot b+b\cdot c+c\cdot a})$.
For CP$^{N-1}$, we use the plaquette loop definition used in Ref.~\cite{Wolff:1992np}
\begin{equation}
    Q = \frac{1}{2\pi}\sum_{r}{\rm Arg}\left(P_{r,r+\mu}P_{r+\mu,r+\mu+\nu}P_{r+\mu+\nu,r+\nu}P_{r+\nu,r}\right), \qquad P_{r,s} = x_r^{\dagger}x_s .
\end{equation}
The topological susceptibility is then defined as
\begin{equation}
    \chi_t = \frac{1}{V}\left(\langle Q^2\rangle - \langle Q\rangle^2\right) .
\end{equation}
We first measure uncooled topological observables, finding good agreement with Ref.~\cite{Wolff:1992np} for CP$^3$. However, this is affected strongly by lattice artefacts, so we focus here on cooled observables. In particular, we cool samples according to eq.~\eqref{eq:cool-cp} for twenty steps before measuring final topological charge and susceptibility values.

\begin{figure}[!t]
    \centering
    \includegraphics{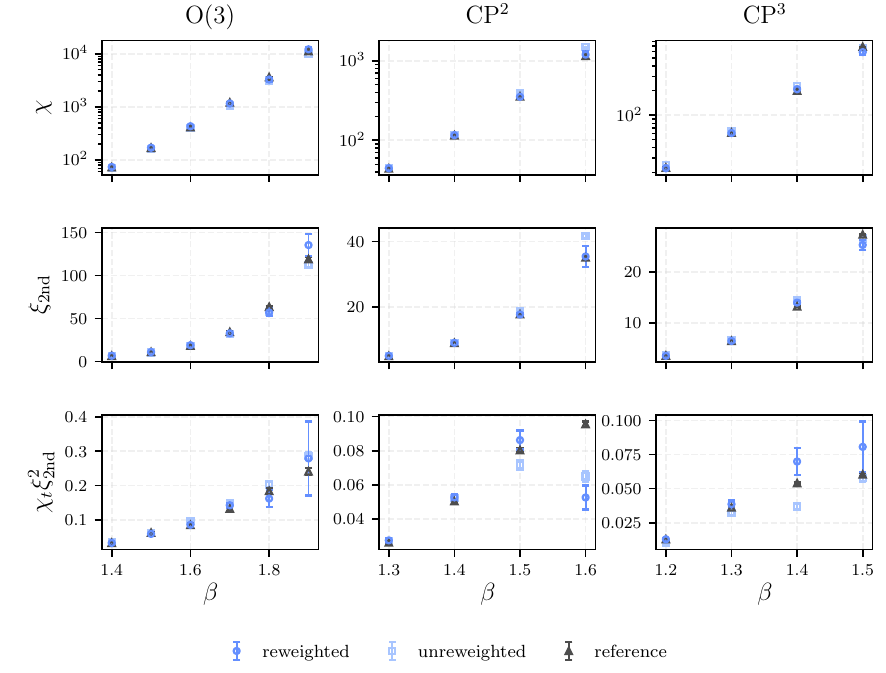}
    \caption{Magnetic susceptibility, second-moment correlation length, and topological susceptibility computed using different methods and for different theories across $\beta$. Topological susceptibilities are multiplied by the square of the central value of reference correlation lengths listed in Table~\ref{tab:res-summary}.}
    \label{fig:obs-global}
\end{figure}

Comparison of results from different sampling methods is presented in Figure~\ref{fig:obs-global}. We observe that reweighting corrects the bias and brings the value closer to the ground truth results within a reasonable error estimate. The precision of the corrections decreases as the ESS deteriorates at large $\beta$ and volume, which is expected since it represents the quality of the estimates. This effect is most prominent in $\chi_t$ for CP$^2$, where the reweighted estimate disagrees with reference results. We argue in Appendix~\ref{app:non-gauss} that this is indicative of the poor coarse model resulting in a non-Gaussian bootstrap distribution, rather than failure of the upscaling process to produce the correct fine configurations.
For all other cases, the topological susceptibilities agree well with the reference ensemble.

\begin{figure}[!t]
    \centering
    \includegraphics{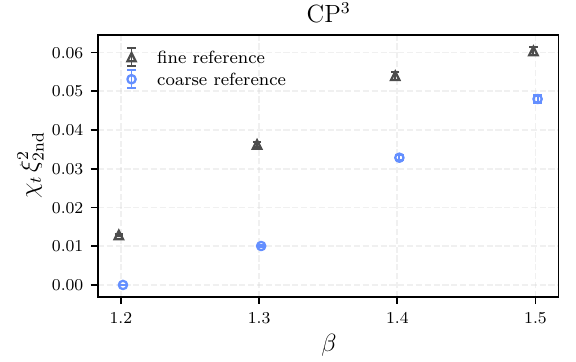}
    \caption{Topological susceptibility, multiplied by the square of the second-moment correlation length at each corresponding level across the sampled $\beta$ for CP$^3$.}
    \label{fig:obs-topo}
\end{figure}

At large $N$ in the continuum limit, the measured $\chi_t\xi_{\rm 2nd}^2$ is expected to converge to an asymptotic value~\cite{Campostrini:1991tw, Campostrini:1991kv}.
This prediction has been tested numerically for CP$^3$ in Ref.~\cite{Campostrini:1992it,Berni:2020ebn}, yielding $\chi_t \xi_{\rm 2nd}^2 \approx 0.06$ as the continuum value, which agrees well with estimates from our method and the reference ensemble. 
A finite continuum limit has also been established for
CP$^2$~\cite{Berni:2020ebn, Bonanno:2022dru}, with
$\chi_t \xi_{\rm 2nd}^2 \simeq 0.11$~\cite{Berni:2020ebn}; our CP$^2$ estimates
increase with $\beta$ and approach this value at the finest lattice spacings.
For O(3), the convergence is known to break down due to short-distance
effects that dominate over the physical topological
charge~\cite{Berg:1981er, Luscher:1981tq, Bonanno:2022dru}, consistent with
the steady growth of our O(3) estimates with $\beta$.
Where the topological fluctuations are long-ranged, it is natural to ask whether the physical information is reconstructed during the upscaling process, or if the coarse samples already carry it. To test that, we measure $\chi_t\xi_{\rm 2nd}^2$ for CP$^3$ blocked reference ensembles and compare the values with those computed on the fine ensembles. Figure~\ref{fig:obs-topo} reveals that at small $\beta$, the topology is mostly introduced by upscaling to the fine samples, while at large $\beta$ the topology is already carried by the coarse samples. The fact that our method effectively reproduces the topological susceptibility on both sides of this cross-over in scales further confirms the generality and effectiveness of the approach.

\section{Conclusions and outlook}
\label{sec:conclusions}

In this work, we have presented a framework for simultaneously learning the inverse and forward real-space RG. The method rests on using stochastic normalising flows to efficiently evaluate Jarzynski's equality, allowing unbiased estimation of the true coarse probability density and providing a way to learn the coarse action using these estimates. Samples from the learned action can be systematically reweighted using the same estimates. Combining high-quality models for the coarse action and SNF therefore leads to an efficient sampling algorithm.

Locality of the upscaling probability distribution plays an important role in increasing the efficiency of both the training and sampling. We verified that the conditional upscaling MCMC produces samples with both short conditional correlation length and autocorrelation time. The short correlation length allows parameterising the flow at each site using a small patch of neighbouring sites and training on a much smaller volume than the physical one. Moreover, the flow is only required to learn to fill in short-ranged information in the lattice, making it possible to use synthetic distributions for the coarse samples used to generate training data. Equilibrium fine-level samples can then be obtained quickly for training or measurements using the conditional MCMC, as it benefits from the short mixing time of the short-distance information on the lattice.

We tested the algorithm on the CP$^{N-1}$ theory with a quartic action, covering cases where $N=2,3,4$ to demonstrate the general capabilities of the algorithm in this particular theory. The flow and coarse action exhibit good training behaviour, with the flow showing favourable scaling when pushed to a large number of training steps. The trained flow reduces the variance of the Jarzynski weight by several orders of magnitude compared to plain AIS sampling at the same number of annealing steps. Meanwhile, the trained coarse actions also managed to approximate the true action, with any remaining bias corrected using the SNF weights. We demonstrate the capability of both networks further by sampling configurations with different couplings, spanning correlation lengths from 3 to 121 lattice units. We observe that our algorithms provide results that are guaranteed to be unbiased and agree well with the reference data where the uncertainties are under control.

This work serves as a proof-of-concept for a combined framework for learning both forward and inverse RG steps via an effective, fully local training procedure. This lays the groundwork for future work in several directions. It is natural to next extend the framework to SU(N) gauge theories and higher dimensions, which present no theoretical obstacles. In practice, this will require effective theory-specific blocking, flow, and energy models to be explored, for example based on existing gauge-equivariant architectures~\cite{Kanwar:2020xzo,Boyda:2020hsi,Favoni:2020reg}. Extending to fermions, on the other hand, requires further theoretical developments in order to identify the appropriate structure for both the learning and sampling problem over levels of a real-space RG hierarchy.

Critically, the current framework inherits the scalable precision set by the stochastic normalising flow weight estimates used at the fine level. This automatically provides a training-independent handle to reduce reweighting noise as long as the short-distance noise remains the limiting factor. A direct analysis of cost required to achieve fixed precision suggests that the current method scales as $O(V_{\rm fine}^2)$, where the number of lattice sites at the fine level is set by the target lattice spacing. This polynomial scaling with a prefactor that is systematically improvable by additional training is promising. However, our perspective is that further algorithmic developments are required for the present sampling framework to address the inherent scaling. Working within the real-space RG framework may provide the needed structure to find such algorithmic developments. This work has established that locality is crucial for allowing both the flow and the coarse action network to be trained in small volume, avoiding volume-scaling in the training cost. Thus, it will be interesting to see whether this property can also be used to reduce the sampling cost. For example, while reweighting estimates are inherently extensive, the stepwise score estimator used in this work features noise that scales only as the \emph{local} error term in the learned flow; it is possible that sampling strategies centred on precise, unbiased coarse-level forces may yield a future path to circumventing the difficult reweighting problem entirely.

Ultimately, it is natural to recursively extend the flow-improved Jarzynski matching used in this work over many levels of an RG hierarchy.
Since the lattice-units correlation length $\xi$ halves at every level of such a hierarchy, traversing only a few levels of the hierarchy is already sufficient to reach a coarse lattice spacing
on which standard MCMC mixes quickly, addressing both ordinary critical slowing down and topological freezing.
This recursive approach combined with the steps outlined above would thus be well-positioned to fundamentally solve critical slowing down in challenging theories, including QCD.

\acknowledgments
We thank Michele Caselle, Anna Hasenfratz, Alessandro Nada, Antonin Portelli, and Octavio Vega for insightful discussions.
The authors acknowledge the use of resources provided by the Isambard-AI National AI Research Resource (AIRR)~\cite{IsambardAI}. Isambard-AI is operated by the University of Bristol and is funded by the UK Government’s Department for Science, Innovation and Technology (DSIT) via UK Research and Innovation; and the Science and Technology Facilities Council [ST/AIRR/I-A-I/1023].
This work has made use of the resources provided by the Edinburgh Compute and Data Facility (ECDF)~\cite{Eddie}.
This project was partially funded by the European Union (ERC, FoundLatt, 101212401). Views and opinions expressed are however those of the author(s) only and do not necessarily reflect those of the European Union or the European Research Council. Neither the European Union nor the granting authority can be held responsible for them. Large language model-based assistants (Claude by Anthropic and Codex by OpenAI) were used to assist with manuscript editing and code development. All content was reviewed and verified by the authors, who take full responsibility for it.

\appendix

\section{Stepwise score derivation}
\label{app:step-score}
We start with equations \eqref{eq:jarz-path} and \eqref{eq:snf-work}, which gives
\begin{equation*}
    \frac{Z_{t+\Delta t}(y)}{Z_{t}(y)} = \mathbb{E}_{F_t(x|y)}[e^{-\Delta W_t}] = \int \mathcal{D}x~e^{-\Delta W_{t}(x,y)}F_{t}(x|y) .
\end{equation*}
Taking the gradient of the logarithm of both sides yields, for a single value of $t$,
\begin{align*}
    \nabla_y\log\left(\frac{Z_{t+\Delta t}(y)}{Z_{t}(y)}\right) &= \frac{\int \mathcal{D}x~\nabla_y\left[e^{-\Delta W_{t}}F_{t}(x|y)\right]}{\int \mathcal{D}x~e^{-\Delta W_{t}}F_{t}(x|y)} \\
    &= \frac{\int \mathcal{D}x~ [\nabla_y\left[e^{-\Delta W_{t}}\right]F_{t}(x|y) + e^{-\Delta W_{t}}\nabla_y\left[F_{t}(x|y)\right]]}{\int \mathcal{D}x~e^{-\Delta W_{t}}F_{t}(x|y)}\\
    &= \frac{\int \mathcal{D}x~ \left[\nabla_ye^{-\Delta W_{t}} - e^{-\Delta W_{t}}[\nabla_y S_{t}(x|y)+\nabla_y\log(Z_t(y))]\right]F_{t}(x|y)}{\int \mathcal{D}x~e^{-\Delta W_{t}}F_{t}(x|y)}\\
    &= \frac{\mathbb{E}_{F_t(x|y)}[\nabla_ye^{-\Delta W_{t}}]}{\mathbb{E}_{F_t(x|y)}[e^{-\Delta W_{t}}]} - \frac{\mathbb{E}_{F_t(x|y)}[e^{-\Delta W_{t}} \nabla_y S_{t}(x|y)]}{\mathbb{E}_{F_t(x|y)}[e^{-\Delta W_{t}}]} +  \mathbb{E}_{F_t(x|y)}[\nabla_y S_{t}(x|y)]\\
    &= \frac{\mathbb{E}_{F_t(x|y)}[\nabla_ye^{-\Delta W_{t}}]}{\mathbb{E}_{F_t(x|y)}[e^{-\Delta W_{t}}]} - \frac{{\rm Cov}(e^{-\Delta W_{t}},\nabla_y S_{t}(x|y))}{\mathbb{E}_{F_t(x|y)}[e^{-\Delta W_{t}}]}.
\end{align*}
Combining this identity with
\begin{equation*}
    \log(p_c(y)) = \log(Z_0(y)/Z) + \sum_t \log(Z_{t+\Delta t}(y)/Z_{t}(y))
\end{equation*}
leads immediately to the stepwise score estimator in eq.~\eqref{eq:score-stepwise-actual}.

\section{Calculation of blocking normalisation}
\label{app:blocking-normalization}

We follow the blocking procedure in Ref.~\cite{Burkhalter:1995dr}. Each coarse site $y_r$ is sampled from a distribution conditioned on the fine variables in the corresponding $2\times 2$ block $B_r$ in the fine lattice. The normalised conditional probability density over the whole lattice is expressed as
\begin{equation*}
    T(y|x) = \prod_r \exp(\beta N\kappa \sum_{s\in B_r} |y_r^{\dagger} x_s|^2)/\mathcal{N}_r ,
\end{equation*}
where $\mathcal{N}_r$ is the normalisation at each block $B_r$. This equation can also be written as
\begin{equation*}
    T(y|x) = \prod_r \exp(\beta N\kappa\ [y_r^{\dagger}Y_ry_r])/\mathcal{N}_r ,
\end{equation*}
where $Y_r = \sum_{s\in B_r}x_sx_s^{\dagger}$.
The Hermitian matrix $\beta N\kappa Y_r$ can be diagonalised such that $\beta N\kappa Y_r = U_r^{\dagger}\Lambda_rU_r$, where $\Lambda_r = \text{diag}(\lambda_r^{(1)}, ..., \lambda_r^{(N)})$. This probability distribution is also known as the (complex) Bingham distribution~\cite{bingham1974antipodally}, and the normalisation constant in this case is proportional to a divided difference~\cite{kent1994complex}:
\begin{equation*}
    \mathcal{N}_r = 2\pi^N\sum_j \frac{\exp(\lambda_r^{(j)})}{\prod_{k\neq j} (\lambda_r^{(j)} - \lambda_r^{(k)})} = 2\pi^N \exp[\lambda_r^{(1)}, ...,\lambda_r^{(N)}] .
\end{equation*}

The eigenvalues $\{\lambda_r\}$ can be computed analytically for $N=2$ and $N=3$. For $N\geq 4$, the eigenvalues need to be computed using linear algebra libraries, which complicates the automatic differentiation. To avoid that, we formulate the equations such that they can be computed using standard matrix multiplication. 

We first note that, following Ref.~\cite{zivcovich2019fast}, the divided difference can be written in terms of the complete symmetric function
\begin{equation*}
    \exp[\lambda_1, ...,\lambda_N] = \sum_m \frac{h_{m}(\lambda_1, ..., \lambda_N)}{(m+N-1)!} ,
\end{equation*}
where we have suppressed the site index and replaced it with the eigenvalue ordering index to simplify the notation. Starting with $h_0 = 1$, we can construct $h_m$ recursively using Newton's identities~\cite{macdonald1998symmetric}
\begin{equation*}
    h_m(\lambda_1, ..., 
    \lambda_N) = \frac{1}{m}\sum_{k=1}^mh_{m-k}(\lambda_1, ..., \lambda_N) \sum_{i=1}^{N}\lambda_i^k = \frac{1}{m}\sum_{k=1}^mh_{m-k}(\lambda_1, ..., \lambda_N)\text{Tr}((\beta N \kappa Y)^k) .
\end{equation*}
This provides a systematic way to approximate $\mathcal{N}_r$ using \emph{only} the matrix powers of $\beta N\kappa Y$ by truncating the series to sufficiently high order.

\section{Details of the machine learning architecture}
\label{app:model-arch}
Both the coarse action and the flow play a central role in this algorithm, allowing us to sample the coarse configurations and upscale them to obtain the fine samples. Here, we describe the architecture details of both networks, covering the number of layers, hidden nodes, activation functions, and the order of the operations.

\subsection{Flow network setup}
The preprocessing block has three components: fine preprocessing, coarse preprocessing, and time embedding. Fine preprocessing applies a masked $K\times K$ convolution around each fine site, producing an $H$-component context vector without direct dependence on the central spin. Coarse preprocessing applies an unmasked $K\times K$ convolution on the coarse lattice and broadcasts the resulting $H$-component vector to a $2\times 2$ block, giving different context vectors to the fine sites associated with each coarse site. The annealing time $t$ is mapped to another $H$-component vector by an MLP and broadcasted over the lattice.

The fine and coarse contexts are each processed by one residual MLP block. They are then concatenated with the time embedding and mapped back to an $H$-component vector. This combined vector is processed by $B$ residual MLP blocks. Each block has width $H$, hidden width $2H$, two SiLU activations, and a residual skip connection. The output head takes the fine centre site, the final context vector, and a separate time embedding. These inputs are processed by an MLP with hidden width $2H$ to produce an $N$-component output vector, which is then projected onto the tangent space of the centre site. The flow networks used throughout this work are all constructed using $K=7$, $H=64$, and $B=2$.

\subsection{Coarse action network setup}
The preprocessing block applies a $K\times K$ convolution on the projector matrix components at each site and produces a vector of size $H$, resulting in a $3H$-component vector when concatenating the three traces. This vector then passes through one residual block, followed by a $3H\to6H\to3H$ MLP, and then $B$ residual blocks. Each residual block has width $3H$, hidden width $6H$, two SiLU activations, and a residual skip connection. This produces another $3H$-component vector, which is then mapped through another MLP of hidden width $6H$ to a scalar action density. The coarse action is the sum of these densities over all coarse sites. All coarse actions used in this work are constructed with $K=3, H=8$, and $B=3$.

\begin{figure}[!t]
    \centering
    \includegraphics{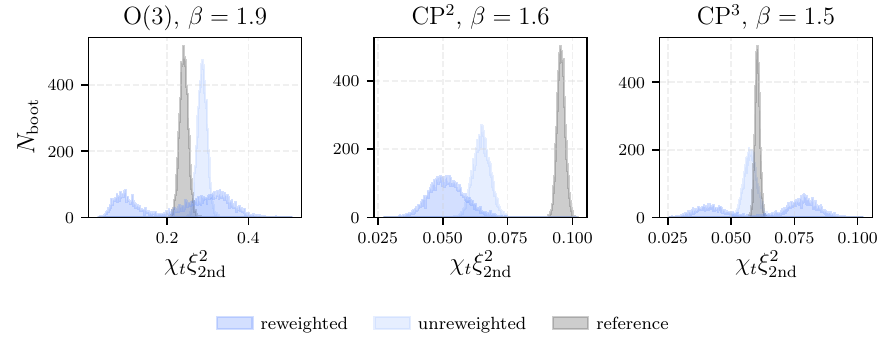}
    \caption{Bootstrap distribution of the estimators of $\chi_t\xi_{\rm 2nd}^2$ for the largest $\beta$ case in each theory.}
    \label{fig:obs-topo-boot}
\end{figure}

\begin{table}[t]
\centering
\begin{tabular}{cccc}
\toprule
Theory & $\beta$ & skewness & excess kurtosis \\
\midrule
O(3) & $1.9$ & $-0.244$ & $-1.372$ \\
CP$^2$ & $1.6$ & $0.228$ & $0.120$ \\
CP$^3$ & $1.5$ & $-0.401$ & $-1.430$ \\
\bottomrule
\end{tabular}
\caption{Skewness and excess kurtosis of the bootstrap distributions of $\chi_t\xi_{\rm 2nd}^2$ non-equilibrium estimator at the largest $\beta$ of each theory.}
\label{tab:chi-t-bootstrap-normality}
\end{table}

\section{Non-Gaussian bootstrap distribution}
\label{app:non-gauss}
As shown in Section~\ref{subsect:res-obs}, measurements in a case with a very small coarse ESS can exhibit tension with the reference estimate. To determine whether this reflects an inadequate Gaussian error approximation, rather than a bias or error in the method, we examine the bootstrap distribution of $\chi_t \xi_{\rm 2nd}^2$ at the largest $\beta$ for each theory. We generate $10^4$ bootstrap samples for each sampling method and show the resulting distributions in Figure~\ref{fig:obs-topo-boot}. While both the reference and unreweighted estimators yield approximately symmetric, bell-shaped distributions, the reweighted estimator has a visibly asymmetric, non-Gaussian distribution. This behaviour is consistent with the small coarse ESS, as a small number of coarse configurations dominate the weight distribution and strongly affect the bootstrap estimate. By the central limit theorem, we expect Gaussianity to be recovered by sampling more coarse configurations.

We further quantify the non-Gaussianity using the sample skewness and excess kurtosis, both of which vanish for a normal distribution~\cite{joanes1998comparing}. Table~\ref{tab:chi-t-bootstrap-normality} shows that O(3) and CP$^{3}$ distributions deviate strongly, while the CP$^{2}$ distributions exhibit a milder deviation, which nonetheless shifts the bootstrap estimate as the samples that dominate the weight come from the low $\chi_t\xi_{\rm 2nd}^2$ region. These departures from zero for the three theories confirm their non-Gaussianity and show that a Gaussian estimate of the bootstrap error is unsuitable without increasing the number of configurations.

\bibliographystyle{JHEP}
\bibliography{main.bib}

\end{document}